# Fermi surface topology of bilayer kagome metals $AV_6Sn_6$ (A = Sc, Y) revealed by high-field quantum oscillations up to 91 T

Ramakanta Chapai,[1,*] Gordon Peterson,[2] Destiny Davis,[1] Maxime Leroux,[3] David Vignolles,[3] Hengdi Zhao,[4] D. Y. Chung,[4] J. F. Mitchell,[4] and Ulrich Welp[4,§]

[1]*Department of Physics, Norfolk State University, Norfolk, VA 23504, USA*
[2]*Department of Chemistry, Haverford College, Haverford, PA 19041, USA*
[3]*LNCMI-EMFL, CNRS UPR3228, Univ. Grenoble Alpes, Univ. Toulouse, INSA-T, Grenoble and Toulouse, France*
[4]*Materials Science Division, Argonne National Laboratory, Lemont, IL 60439, USA*

Kagome lattice materials are known for hosting a variety of correlated electronic states and novel electronic and magnetic phenomena, including geometrically frustrated magnetism, non-trivial band topology, anomalous magnetotransport, charge density wave (CDW), and superconductivity. Here, we present quantum oscillation measurements on the double-layer Kagome metals $YV_6Sn_6$ (YVS) and $ScV_6Sn_6$ (SVS) in pulsed magnetic fields up to 91 T. In YVS, our high-field data reveal a large electron pocket with a quantum oscillation frequency of 8.8 kT and a heavy effective mass of 2.8 $m_0$ ($m_0$ is the free-electron mass). This large pocket occupies approximately 67% of the Brillouin zone (BZ) area. In SVS, this orbit is replaced by an orbit with a frequency of 2.7 kT, which is not expected to arise in the hexagonal structure of YVS but is a direct manifestation of the BZ folding that occurs in SVS due to the transition into the CDW state. Density functional theory (DFT) calculations for YVS, SVS, and the isostructural analogue $LuV_6Sn_6$ (LVS) reveal that changing the *A*-site ion produces a rigid shift in the electronic structure. The Fermi energy ($E_F$) is found to lie inside a broad minimum of the density of states (DOS) with van Hove singularities making only a minor contribution to the DOS. Our results imply that the unconventional temperature dependences of the resistivity and magnetic susceptibility in SVS are primarily caused by large-scale features of the DOS, i.e., a steep drop near 0.1 eV below $E_F$, rather than van Hove singularities or the CDW state.

* rchapai@nsu.edu | § welp@anl.gov

# INTRODUCTION

Kagome lattice materials have emerged as a versatile platform in condensed matter physics due to their ability to host a range of correlation-driven electronic phenomena arising from the interplay of lattice geometry, band topology, and many-body electronic interactions [1-6]. Their quasi-two-dimensional network of corner-sharing triangles supports flat bands, Dirac crossings, and van Hove singularities (vHS), which collectively enhance the likelihood of correlation-driven electronic instabilities such as CDW, unconventional superconductivity and magnetism, and nontrivial topological states [1]. A well-studied example is the kagome $XV_3Sb_5$ ($X$ = K, Rb, Cs) family, where superconductivity, CDW, and vHS near the Fermi level appear together [7-12]. Quantum oscillation studies on these materials have revealed substantial Fermi-surface reconstruction within the CDW phase [13].

Beyond the $XV_3Sb_5$ series, the bilayer kagome systems $AV_6Sn_6$ [14-17] and $ANb_6Sn_6$ [18-21] have been explored in the search for possible superconductivity. However, superconductivity has been elusive as of yet. Nevertheless, in these materials families, substituting different *A*-ions allows one to explore both magnetic systems and nonmagnetic analogues, creating a framework for isolating the roles of topology, magnetism, and structural modulation. Among these compounds, $ScV_6Sn_6$ (SVS) and $YV_6Sn_6$ (YVS) form a particularly compelling pair; both crystallize in the same hexagonal structure, yet they exhibit remarkably different electronic behavior. SVS undergoes a CDW transition near 90 K [17] accompanied by a reconstruction of the Fermi-surface [22-24]. In contrast, YVS shows no signatures of CDW order down to 1.8 K and retains a large, unreconstructed Fermi surface [25, 26]. In addition, unconventional temperature dependences of the resistivity and of the magnetic susceptibility have been observed in several bilayer kagome materials [14, 15, 18, 19, 27-31]. Their cause is still under investigation, and mechanisms related to the CDW state [14] or vHS [32] have been proposed.

In this work, we employ high-field quantum oscillation measurements together with density functional theory (DFT) calculations to probe the Fermi surface and topological properties of SVS and YVS, and to establish correlations with transport and thermodynamic properties. Using highly sensitive tunnel diode oscillator (TDO) techniques [33-36] in pulsed magnetic fields up to 91 T, we observe Shubnikov–de Haas (SdH) oscillations near the quantum limit in both compounds. In YVS, our high-field data reveal a large electron pocket with frequency of 8.8 kT and heavy effective mass of 2.8 $m_0$ occupying approximately 67% of the Brillouin zone (BZ) area. In SVS, this orbit is replaced by a 2.7 kT frequency that is not expected to arise in the hexagonal structure of YVS. We identify this frequency as originating from the formation of the CDW state thereby, to our knowledge, presenting the first direct measurement of the BZ folding in SVS in the CDW state. Furthermore, analysis of the Berry phases extracted from Landau-level fan diagrams near the quantum limit provides evidence for non-trivial topological character of the low-frequency orbits, which exhibit light cyclotron masses ($\sim 0.25m_0$), consistent with Dirac-like dispersions. Our estimates place the Dirac point at approximately 82 meV in SVS and 99 meV in YVS below the Fermi level, consistent with angle-resolved photoemission spectroscopy (ARPES) measurements [37]. DFT calculations of YVS, SVS and the isostructural analogue $LuV_6Sn_6$ (LVS) reveal that changing the *A*-site ion amounts to a rigid shift of the electronic structure, resulting in drastic changes in the Fermi surface topology. The Fermi energy is found to lie inside a broad minimum of the density of states (DOS) with vHSs making only a minor contribution to the DOS. Our results imply that the unconventional temperature dependences of the resistivity and susceptibility are primarily caused by large-scale features of the DOS, i.e., a steep drop near 0.1 eV below $E_F$, rather than vHSs or the CDW state.

## METHODS

Single crystals of $AV_6Sn_6$ ($A$ = Sc, Y) were grown using a self-flux method similar to that described in previous studies [15, 17]. The crystal structure of the as-grown samples was determined by single-crystal X-ray diffraction (XRD) measurements (Bruker SMART APEX II, Mo $K_\alpha$ radiation). Details of the structural refinement are provided in the Supplementary Materials [38]. The XRD results confirm that the $AV_6Sn_6$ crystals crystallize in the hexagonal structure ($P6/mmm$, space group 191), consistent with previous studies [17]. Electrical resistivity was measured using the standard four-probe technique in a Physical Properties Measurement System (PPMS DynaCool, Quantum Design). Magnetization measurements were performed using a SQUID magnetometer (MPMS 3, Quantum Design). Quantum oscillation measurements were carried out using the TDO technique [33-36] at the pulsed-field facility in the Toulouse National Intense Magnetic Field Laboratory (LNCMI-T, CNRS) in fields up to 91 T as described in more detail in Ref. [38].

DFT-based calculations were performed to compute the electronic structures of $ScV_6Sn_6$ , $YV_6Sn_6$ and $LuV_6Sn_6$ using the projector augmented wave method (PAW) as implemented in the Vienna Ab-initio Simulation Package (VASP) within the generalized gradient approximation (GGA) using the revised Perdew-Burke-Ernzerhof exchange-correlation functional for solids (PBEsol) [39-41]. Effects from spin-orbit coupling were included in the calculations, and a plane wave energy cutoff of 351 eV was used. Potentials for each atom were chosen corresponding to the following electron configurations: Sc ($3s^23p^63d^24s^1$), Y ($4s^24p^64d^25s^1$), V ($3s^23p^63d^44s^1$), Lu ($5p^65d^16s^2$) and Sn ($4d^{10}5s^25p^2$). Geometry relaxation and self-consistent charge density calculations were determined to a convergence level of $10^{-8}$ eV against a $12 \times 12 \times 4$ $\Gamma$-centered $k$-point grid generated by VASPKIT [42], corresponding to a maximum distance between $k$-points of ~0.157 $Å^{-1}$. The density of states was determined using the same $k$-point mesh, and the Fermi surface was calculated using a $24 \times 24 \times 11$ $\Gamma$-centered $k$-point mesh spanning the Brillouin zone (maximum distance between $k$-points of ~ 0.063 $Å^{-1}$). The band structure was determined along high symmetry $k$-point paths through the Brillouin zone. The *Fermisurfer* software was used to visualize the Fermi surface [43], and the band structure was plotted using the *pymatgen* python library [44]. Calculations of the cyclotron effective masses and quantum oscillation frequencies were performed using the *skeaf* program [45].

## RESULTS AND DISCUSSION

Figure 1 summarizes the macroscopic characteristics of our samples, namely the temperature dependence of their resistivity and magnetic susceptibility. Fig. 1(a) shows the temperature dependence of the *in-plane* electrical resistivity, $\rho_{ab}(T)$, of SVS, which displays a clear anomaly at $T_{\mathrm{CDW}}$ ~ 90 K associated with the onset of CDW order characterized by a propagation vector (1/3, 1/3, 1/3) [17]. At this transition, SVS undergoes a $1^{\mathrm{st}}$ order transformation from the high-temperature hexagonal phase ($P6/mmm$) to the low-temperature rhombohedral phase ($R32$) accompanied by a $\sqrt{3} \times \sqrt{3} \times 3$ lattice reconstruction [17]. The inset of Fig. 1(a) highlights the field-induced resistivity difference, $\rho(9\,\mathrm{T}) - \rho(0\,\mathrm{T})$, revealing a pronounced positive magnetoresistance (MR) below $T_{\mathrm{CDW}}$ in SVS (sky blue) exceeding 25 % at low temperatures. Similar MR enhancement has been observed in several other kagome metals hosting CDW order, including $CsV_3Sb_5$, and has been attributed to the reconstruction of the electronic structure associated with the CDW phase [46-48]. In contrast, the $\rho_{ab}(T)$ data for YVS (shown in Fig. 1(b)), which has no CDW, decreases monotonically with temperature without any detectable anomalies, and the MR at low temperatures is small.

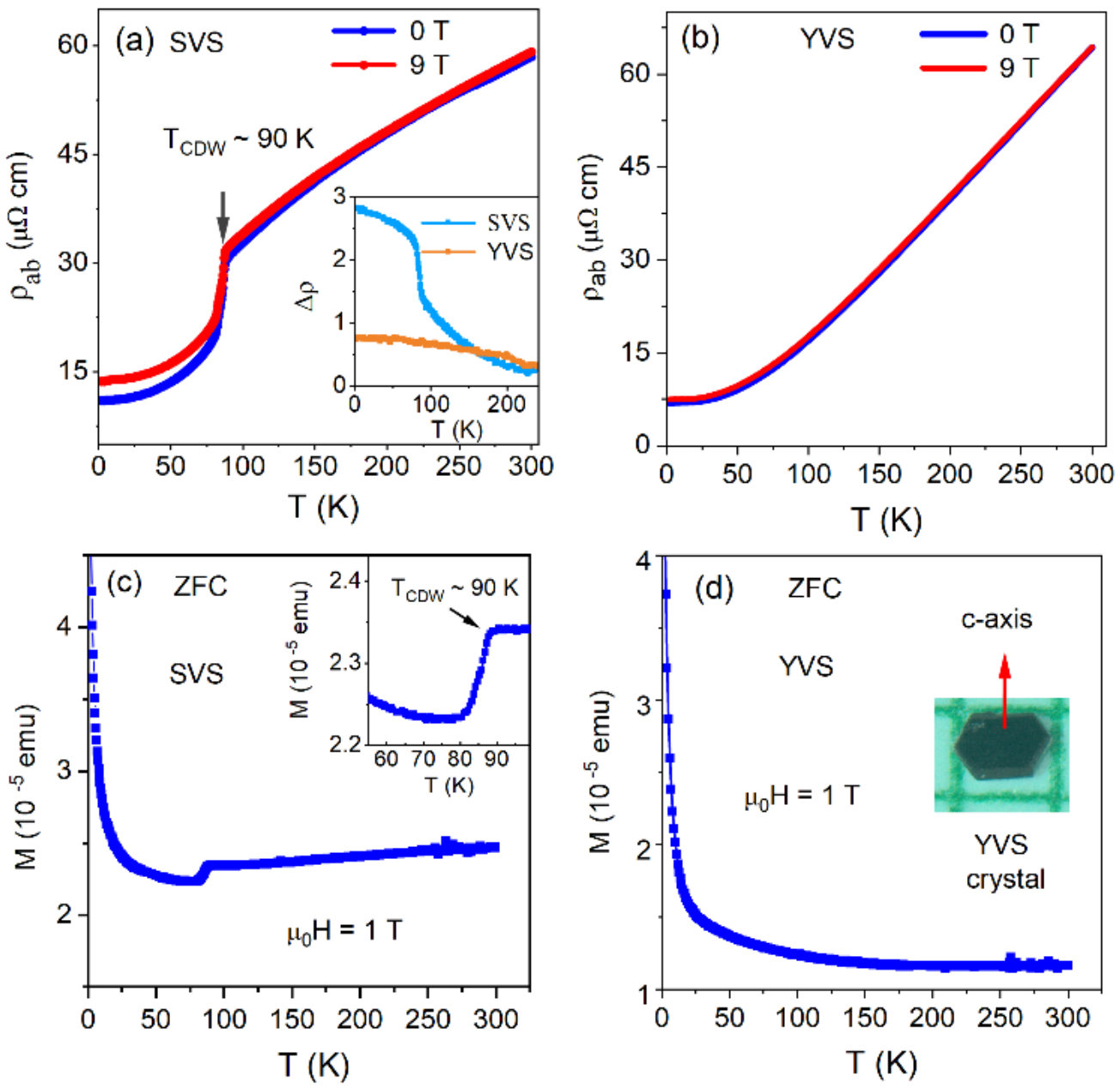

FIG. 1. (a, b) Temperature dependence of the *in-plane* electrical resistivity $\rho_{ab}(T)$ of SVS and YVS measured at 0 T (blue) and 9 T (red). The inset in (a) shows the difference: $\Delta\rho = \rho$ (9 T) – $\rho$ (0 T) for both compounds. SVS exhibits a clear anomaly near $T_{CDW} \approx 90$ K and significant positive magnetoresistance, whereas YVS shows no CDW signature and negligible field response. (c) Zero-field-cooled (ZFC) magnetization of SVS showing an anomaly near the CDW transition temperature. (d) ZFC magnetization of YVS with the absence of CDW-related anomalies. Inset: An optical image of a representative YVS single crystal, with the crystallographic *c*-axis indicated by the red arrow. The magnetic field of 1 T was applied perpendicular to the *c*-axis.

The corresponding temperature-dependent magnetization data $M(T)$ are shown in Figs. 1(c, d). $M(T)$ of SVS exhibits a clear anomaly near $T_{\mathrm{CDW}}$, consistent with the onset of CDW order, whereas such anomaly is absent in YVS. The results shown in Fig. 1 are consistent with previous reports [14-17], revealing that our samples display the expected behavior. We note that the temperature dependence of the resistivity and susceptibility of SVS is rather unconventional, which we will discuss in more detail below in conjunction with the electronic band structure and Fermi surface topology.

Figure 2(a) displays the field dependence of the TDO frequency $f_{\mathrm{TDO}}(B)$ of single-crystalline YVS, measured at 1.5 K in magnetic fields applied parallel to the $c$-axis. The TDO response $f_{\mathrm{TDO}}(B)$ exhibits clear quantum oscillations at high fields (above 10 T). These data were fitted with a third-order polynomial to remove the nonoscillatory background (see [38] for details of the background subtraction). As the oscillatory TDO signal is a measure of the temperature and field dependence of the conductivity, we use the Lifshitz-Kosevich (LK) formalism for the analysis of Shubnikov–de Haas (SdH) oscillations [13, 49-51]:

$$\Delta\sigma_{xx} = A_o \left(\frac{B}{F}\right)^{\lambda} R_T R_D R_S \cos[2\pi \{\frac{F}{B} - (\frac{1}{2} - \Phi)\}] \tag{1}$$

where $F$ (in units of Tesla) is the frequency of the oscillation, $R_T = \frac{A \left(\frac{m^*}{m_0}\right)\frac{T}{\langle B \rangle}}{Sinh(A \left(\frac{m^*}{m_0}\right)\frac{T}{\langle B \rangle})}$ is the thermal damping factor, $A = \frac{2\pi^2 k_B m_0}{e\hbar}$ = 14.69 T/K, $R_D = exp\left(-A\frac{m^*}{m_0}\frac{T_D}{B}\right)$ is the Dingle damping factor ($T_D$ is the Dingle temperature), $R_S = \cos(\pi \mathrm{g}^* \frac{m^*}{2m_0})$ is the spin reduction factor, $m^*$ is the cyclotron effective mass given as $m^* = \hbar^2/2\pi \; \partial S_k/\partial E|_{E_F}$, and $g^*$ is the effective $g$ factor. $S_k$ is the cross-sectional area of extremal orbits on the Fermi surface in a plane perpendicular to the applied field and is related to the measured oscillation frequency through the Onsager relation $F = (\hbar/2\pi e)S_k$. The effective field, $1/\langle B \rangle$, entering the thermal damping factor is determined through the lower and upper limits of the FFT window used in determining the oscillation amplitudes as $1/\langle B \rangle = (1/B_{min} + 1/B_{max})/2$. The exponent $\lambda$ is equal to 0 for a 2D system and ½ for a 3D system. In addition, $\Phi = \frac{\Phi_B}{2\pi} + \delta$ where $\Phi_B$ is the Berry phase and $\delta = 0$ for a 2D and $\pm 1/8$ for a 3D FS, where $\pm$ sign corresponds to minima (+) / maxima (-) of the cross-sectional area of the FS for the case of an electron band. For a 3D hole band, the sign of $\delta$ is opposite [52]. We restrict the analysis of the field and temperature dependence of the oscillation amplitudes to orbits that are sufficiently well separated in the spectrum.

Fast Fourier transform (FFT) analysis of the oscillatory signal of YVS is shown in Fig. 2(b) revealing three frequencies, $F_\alpha$ = 50 T, $F_\beta$ = 166 T, and $F_\gamma$ = 8794 T; additional weak features at 1211 and 1426 T, marked with asterisks, will be discussed below. This spectrum agrees well with recent reports [25, 26]. A fit of the temperature dependence of the FFT amplitudes of the three frequencies to the thermal damping factor of the LK formula (see Fig. 2(c)) yields cyclotron effective masses of $m_\alpha^* = 0.34m_0$, $m_\beta^* = 0.39m_0$, and $m_\gamma^* = 2.78m_0$.

We perform DFT calculations to connect these quantum oscillation data to the electronic band structure of YVS and achieve reasonable agreement between experimental values of frequencies and effective masses and their simulations. Here, the calculated frequencies and effective masses are quite sensitive to the exact position of the Fermi energy. We investigated the effects of applying many possible shifts to the computational Fermi energy to find the best alignment to our experimental data and determined that a shift of –10 meV yields the overall best fit. This shift is applied for calculations of all orbits in YVS, and the un-shifted values are included in Ref. [38].

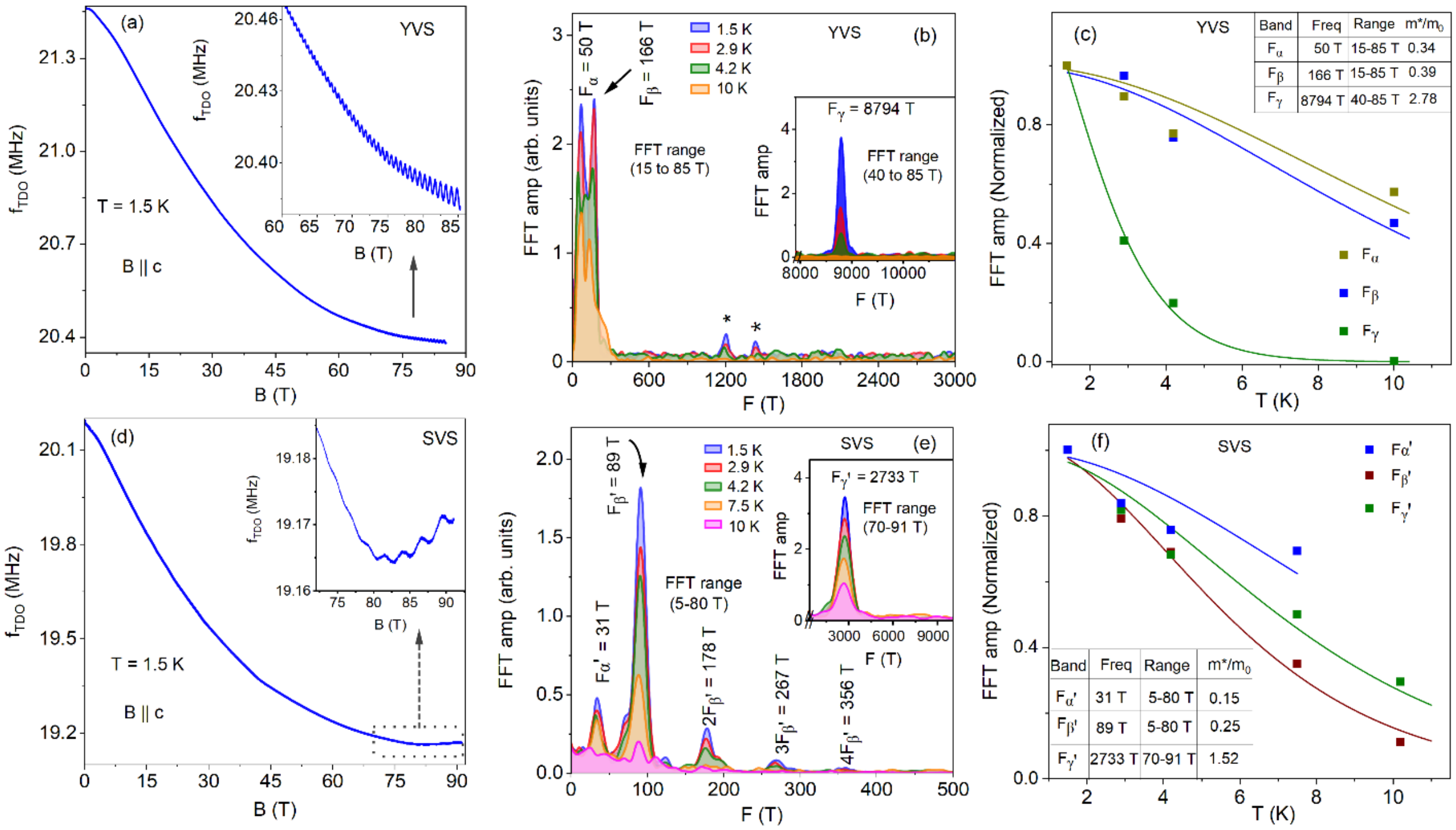

FIG 2. (a) Magnetic-field dependence of the TDO frequency, $f_{TDO}(B)$ of YVS measured at 1.5 K with $B \parallel c$. Inset shows $f_{TDO}(B)$ above 60 T, highlighting the onset of high-frequency quantum oscillations. (b) FFT spectra extracted over the indicated field ranges at various temperatures. Inset highlights high-frequency components. (c) Temperature dependence of the normalized FFT amplitudes for selected YVS bands. Solid lines represent fits using the thermal damping term of the Lifshitz–Kosevich (LK) formula [49-51]. (d) $f_{TDO}(B)$ of SVS at 1.5 K with $B \parallel c$. The inset shows $f_{TDO}(B)$ above 70 T, where clear oscillations corresponding to the folded Fermi surface emerge. (e) FFT spectra at multiple temperatures. The inset highlights the dominant high-frequency component. Numbers in parentheses denote the respective magnetic-field ranges used for the FFT analyses. (f) Temperature evolution of the FFT amplitudes for selected SVS bands, with solid lines representing fits of the thermal damping term of the LK formula.

A full comparison of our experimental and calculated orbits is compiled in Table I, while Figs. 3(a) and 3(b) shows the DFT-calculated band structure and Fermi surface. Our calculations reveal a large, heavy orbit with a frequency of 9486 T – arising from the large barrel-shaped electron surface centered on the ΓA line and amounting to approximately 67 % of the in-plane Brillouin zone area – corresponds to the $F_\gamma$ . We additionally find that the $F_\alpha$ frequency originates from a small electron pocket near the K-point, and $F_\beta$ stems from the hole Fermi surface sheet located on the LM line. Our DFT calculations did not yield quantum oscillation frequencies in the range of 1.2 to 1.4 kT for any shift of the Fermi energy that maintains a reasonable account of $F_\alpha$, $F_\beta$ and $F_\gamma$ . Previous work [25, 26] has assigned these frequencies to the Fermi surface sheet that we have attributed to $F_\beta$ , and which we find to be clearly too small. One notes that depending on the Fermi energy shift, various small orbits may appear, but all have frequencies that are much smaller than 1 kT. Possible origins of these frequencies are discussed further below.

In addition to the observed frequencies, our DFT calculations also predict an additional frequency at ~5.5 kT with an effective mass of ~1.2 $m_0$ corresponding to the neck orbit of the large Fermi surface sheet centered on A. We do not experimentally observe this orbit despite seeing the much larger and heavier $F_\gamma$ orbit. We attribute this observation to the unusual shape of the large Fermi surface (blue in Fig. 3(a)). This surface is quasi-two-dimensional near $k_z = 0$ at the center of the Brillouin zone, while at the top and bottom of the zone near $k_z = \pm 1/2$ it resembles a conventional warped cylinder. The over-all amplitude of the quantum oscillation ($A_0$ in Eq. (1)) contains a factor of $1/\sqrt{\partial^2 S/\partial k_\parallel^2}$ [49] which accounts for the dephasing of oscillations arising from orbits whose area is a function $k_{||}$, the component of the wave vector parallel to the field ($k_z$ in our case). Thus, a substantial enhancement of $A_0$ arises when the curvature of the Fermi surface becomes small as happens near $k_z \sim 0$ in YVS, thereby enabling the detection of the $F_\gamma$ orbit.

Figure 2(d) shows the field dependence of the TDO frequency for SVS at 1.5 K. The FFT spectra of the oscillatory signal are shown in Figs. 2(e) revealing three fundamental frequencies at $F'_\alpha = 31$ T, $F'_\beta = 89\ T$ and $F'_\gamma = 2733$ T, the latter becoming observable in fields above ~65 T. In addition, a series of harmonics associated with $F'_\beta$ are observed at 178 T ($2F'_\beta$), 267 T ($3F'_\beta$), and 356 T ($4F'_\beta$). A fit of the temperature dependence of the FFT amplitudes of the three fundamental frequencies to the thermal damping factor of the LK formula (see Fig. 2(f)) yields cyclotron effective masses of $m_\alpha^{*\prime} = 0.15m_0$, $m_\beta^{*\prime} = 0.25m_0$, and $m_\gamma^{*\prime} = 1.52m_0$. In addition to bands with very light masses, already seen in previous studies [22-24, 53] we observe a ‘heavier’ band with effective mass of ~1.5. Heavier bands are expected as van Hove singularities are contributing to the electronic structure near the Fermi energy [25, 54]. The effective mass extracted for the 178 T frequency is nearly twice the fundamental mass $m_\beta^{*\prime}$ [Fig. S2(b), [38]], confirming its $2^{nd}$ harmonic origin. The $3^{rd}$ and $4^{th}$ harmonic are too weak to allow a determination of their effective masses.

Figures 3(e) and 3(f) present the Fermi surface and band structure of SVS as calculated in the rhombohedral (*hR*) Brillouin zone corresponding to the low-temperature CDW phase.

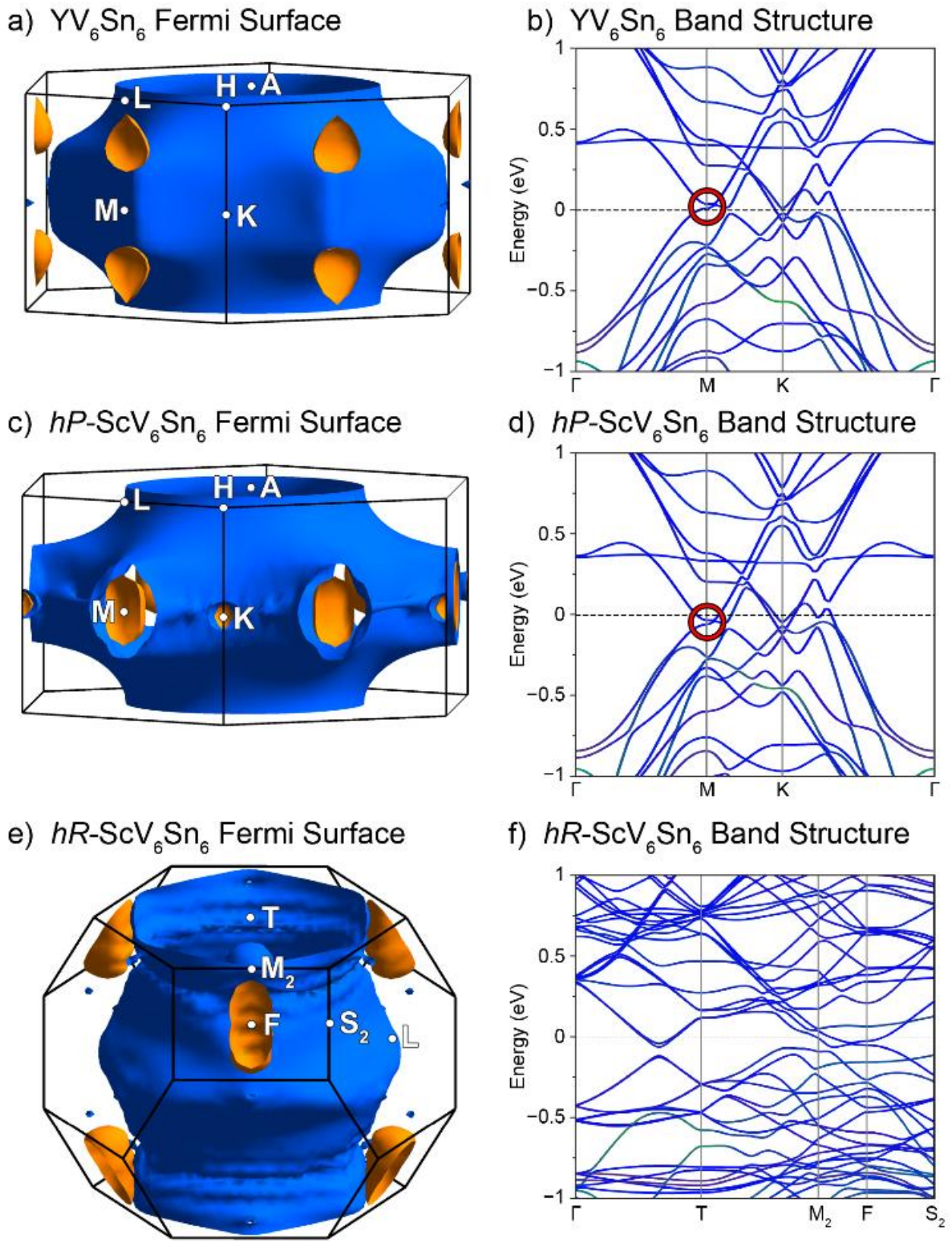

FIG. 3. The left column shows the Fermi surfaces of (a) YVS, (c) SVS above the CDW transition (primitive hexagonal), and (e) SVS below the CDW transition (rhombohedral). The blue and orange sheets arise from different bands, and high-symmetry points are marked. The right column shows the corresponding band structures along selected high-symmetry *k*-paths for (b) YVS, (d) primitive hexagonal SVS, and (f) rhombohedral SVS. For all three structures, the states near the Fermi energy are predominantly derived from vanadium. The red circles in (b) and (d) mark the pair of van Hove singularities (vHs) near the Fermi energy. Flat bands appear near 0.4 eV.

In order to facilitate direct comparison with YVS, we also present the corresponding data for the hexagonal primitive (*hP*) high-temperature phase in Figs. 3(c) and 3(d). For SVS, the experimental quantum oscillation results are well reproduced without applying a shift of the Fermi energy (Table I). In particular, we identify frequencies well matched to $F'_\alpha$ and $F'_\beta$ (44 T and 117 T, respectively) arising from small concentric electron pockets present in both the primitive and rhombohedral Brillouin zones. In the rhombohedral zone, these pockets are centered on the ΓT-line at rhombohedral coordinates (1/3, 1/3, 1/3) as shown in Fig. 3(e). In the primitive zone, these pockets are located on the K-point (see Fig. 3(c)). Our DFT calculations yield an additional frequency near 113 T (see Table I) with effective mass of $0.4m_0$ originating from the electron pocket centered on the rhombohedral F-point (Fig. 3(e)) which corresponds to the primitive M-point in Fig. 3(c). Here, it is likely that our experimental resolution is not sufficient to separate this frequency from $F'_\beta$ and that the quantum oscillation data are dominated by the low-mass $F'_\beta$ band. Frequencies matching the $F'_\alpha$ and $F'_\beta$ are found in our calculations of both the primitive and rhombohedral Brillouin zones, however, the high-frequency $F'_\gamma$ oscillation is only reproduced in the rhombohedral phase, providing direct evidence of the folded Fermi surface arising in response to the CDW state. In this state, large hole sheet that dominates the Fermi surface in the high-temperature primitive phase (Fig. 3(c), blue) becomes extensively folded, resulting in the corrugated cylindrical shape shown in Fig. 3(e).

Table I: Summary of the experimental and DFT results on quantum oscillations in YVS and SVS. Included are the labels of the oscillations corresponding to Fig. 2(b, e), the values of oscillation frequency $F$ in units of Tesla, the effective mass $m^*$ in units of the free electron mass $m_0$, the character of the orbit (electron or hole), its centering given by the high symmetry point or explicit coordinates, whether the orbit is maximal (belly) or minimal (neck), and the shift of the Fermi energy used in the DFT calculations. The calculated values for SVS refer to the rhombohedral structure.

| Compound | Orbit | F-exp (T) | $m^*$-exp | F-calc (T) | $m^*$-calc | e/h | Notes | $E_F$ shift (meV) |
|---|---|---|---|---|---|---|---|---|
| YVS | $\alpha$ | 50 | 0.34 | 22 | 0.19 | e | K, belly | −10 |
| | $\beta$ | 166 | 0.39 | 150 | 0.44 | h | (1/2,0,0.27), belly | −10 |
| | $\gamma$ | 8794 | 2.78 | 9486 | 2.63 | e | Γ, belly | −10 |
| | | 1211 | — | — | — | | | |
| | | 1426 | — | — | — | | | |
| | | — | — | 5606 | 1.21 | e | A, neck | −10 |
| SVS | $\alpha'$ | 31 | 0.15 | 44 | 0.23 | e | (1/3,1/3,1/3), belly | 0.0 |
| | $\beta'$ | 89 | 0.25 | 117 | 0.26 | e | (1/3,1/3,1/3), belly, up to 4th harmonic | 0.0 |
| | $\gamma'$ | 2733 | 1.52 | 2708 | 1.59 | h | T, belly | 0.0 |
| | | — | — | 113 | 0.4 | e | F, belly | 0.0 |
| | | — | — | 1735 | 3.62 | h | (1/3,1/3,1/3), neck | 0.0 |
| | | — | — | 4110 | 2.04 | h | Γ, belly | 0.0 |

Our DFT calculations identify the extremal orbit centered on the T-point at the top and bottom of this cylindrical sheet in the rhombohedral Brillouin zone as the origin of the $F'_\gamma$ frequency, with a calculated frequency of 2708 T. To our knowledge, this finding constitutes the first direct observation of the folding of the Fermi surface arising due to the CDW state. Two additional large frequencies are expected (see Table I), one stemming from the neck orbit centered at (1/3, 1/3, 1/3) and the other from the belly centered on Γ. We do not observe these orbits experimentally, most likely due to their high effective masses, large size, and lack of the 2D-enhancement factor mentioned above.

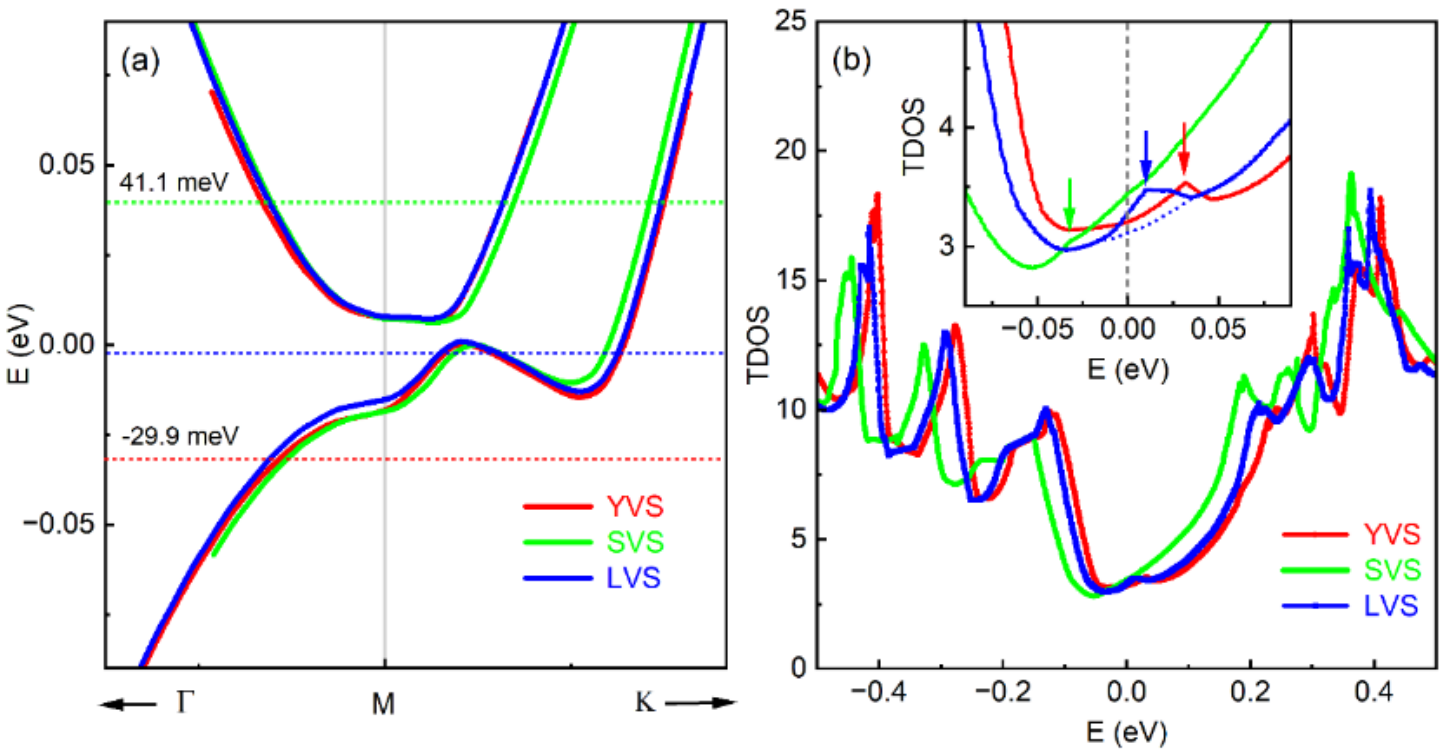

FIG. 4. (a) Dispersion of the electronic bands in the vicinity of the vHS as marked by circles in Fig. 3 drawn on enlarged scales. Data for $LuV_6Sn_6$ (LVS) are also included. The colored dotted lines mark the shifted Fermi levels of YVS and SVS, respectively, with the amount of shift indicated. (b) The total density of states (TDOS) near the Fermi energy as calculated from DFT presented without any shifts. The almost rigid shift of the density of states between materials is clearly seen. The large maximum near 0.4 eV stems from the flat bands. The vHS, marked by arrows, are seen as cusps in the density of states in the zoom-in shown in the inset. The dotted blue line indicates the baseline used to assess the effect of vHS, in this case for LVS.

Figure 4(a) shows the electronic bands in the vicinity of the vHSs for YVS, high-temperature phase of SVS, and the analogous compound $LuV_6Sn_6$ (LVS). The band structure and Fermi surface calculations for LVS are shown in Fig. S6 [38]. Overall, the results for LVS agree with previous reports [14, 55]. Fig. 4(a) was constructed by aligning the energies of the upper band at the M point in YVS, SVS, and LVS, which highlights the near perfect overlap between the band structures, differing only by placement of the Fermi level (the zero point of the energy axis). The Fermi level of each structure is marked with a dotted line, showing that the Fermi levels of YVS, SVS, and LVS fall below, above, and between the pair of vHSs at the M point, respectively. While it is expected that the band structures should be similar for the three materials since the $V_6Sn_6$-unit stays the same, it is nevertheless remarkable how accurate the coincidence is. This can be directly related to the change in the *a*-axis lattice constants which shrink in the same order, see Tables S1,

S2 [38] and [14]. The *c*-axis is essentially constant. The rigid shift of the band structure is also seen in the energy dependence of the total density of states (TDOS), $D(E)$, shown in Fig. 4(b). The Fermi energy falls near a deep minimum in $D(E)$ resembling a pseudogap. Similar $D(E)$ have been noted before for various Kagome materials [15, 21, 24, 25, 54, 56]. The dominant features at low energies are a steep drop in $D(E)$ near -0.1 eV and a gradual, almost quadratic increase towards positive energies. The vHSs appear as cusp-like features as is expected for a 3D electronic system (more clearly seen in the inset of Fig. 4(b)) without a divergence of the density of states itself, which would arise in 2D systems or high-order vHSs [57, 58]. Overall, the vHSs in YVS, LVS and SVS contribute a rather weak feature in $D(E)$. The Fermi energy resides on a baseline which, owing to the rigid shift, becomes significantly steeper while moving from Y to Lu to Sc.

To compare quasiparticle scattering across the observed orbits in SVS and YVS, we examine how the quantum oscillation amplitudes vary with magnetic field. We extract the Dingle temperatures by fitting the field dependence of the oscillation amplitudes to the Dingle damping factor in Eq. (1), as shown in Fig. 5. The low-frequency branches $\beta'$ and $\beta$ exhibit relatively small Dingle temperatures of 3.2 ± 0.5 K and 4.0 ± 0.6 K respectively, corresponding to longer quantum lifetimes and higher mobilities. In contrast, the higher frequency branches $\gamma'$ and $\gamma$ show larger Dingle temperatures of 6.0 ± 1.0 K and 15.3 ± 0.8 K respectively, indicating enhanced quasiparticle scattering. The observation of quantum oscillations from a large orbit with a Dingle temperature of approximately 15 K is remarkable and is a further manifestation of the importance of the 2D-enhancement factor near $k_z = 0$.

Overall, the Dingle plots have the expected shape; in particular, we do not observe pronounced curvature or a non-monotonic variation as might arise for example in the case of magnetic break-down [34, 49, 59-61]. Magnetic breakdown [13, 49, 62, 63] can arise when two extremal orbits on different sheets of the Fermi surface are so close (in *k*-space) that an electron (hole) can tunnel from one orbit to the other and continue its trajectory. The probability for such event increases with applied field as $exp(-B_0/B)$, where $B_0$ is the breakdown field that is determined by the *k*-space geometry of the junction. Considering the very high applied fields of the order of 90 T and the close approach of the 2733 T orbit to the Brillouin zone boundary (Fig. 3(e)), break-down orbits could be expected. However, due to the three-dimensional stacking in the repeated zone scheme (see Fig. S3, [38]) there are in fact no close adjacent extremal orbits to support break-down. Furthermore, we do not observe additional oscillation frequencies in SVS that would result from breakdown orbits. However, in the case of YVS, magnetic breakdown could arise and possibly explain the oscillation frequencies near 1.2 kT and1.4 kT that are not captured in DFT. Breakdown junctions could be located at the M-points where the star-shaped protrusions of the large Fermi surface sheet get close, see Fig. S4 [38]. Three consecutive tunneling events would effectively create a hole orbit centered on the K-point with a probability of $exp(-3B_0/B)$. Approximating this orbit as an equilateral triangle suspended by the three M-points one finds an area that equals 1/8 of the full hexagonal Brillouin zone and corresponding to a frequency of ~2 kT. The actual area is larger owing to the convex curvature of the orbit between the M-points. This estimate indicates that this mechanism may not account for the observed additional oscillations, and that their origin requires further investigations.

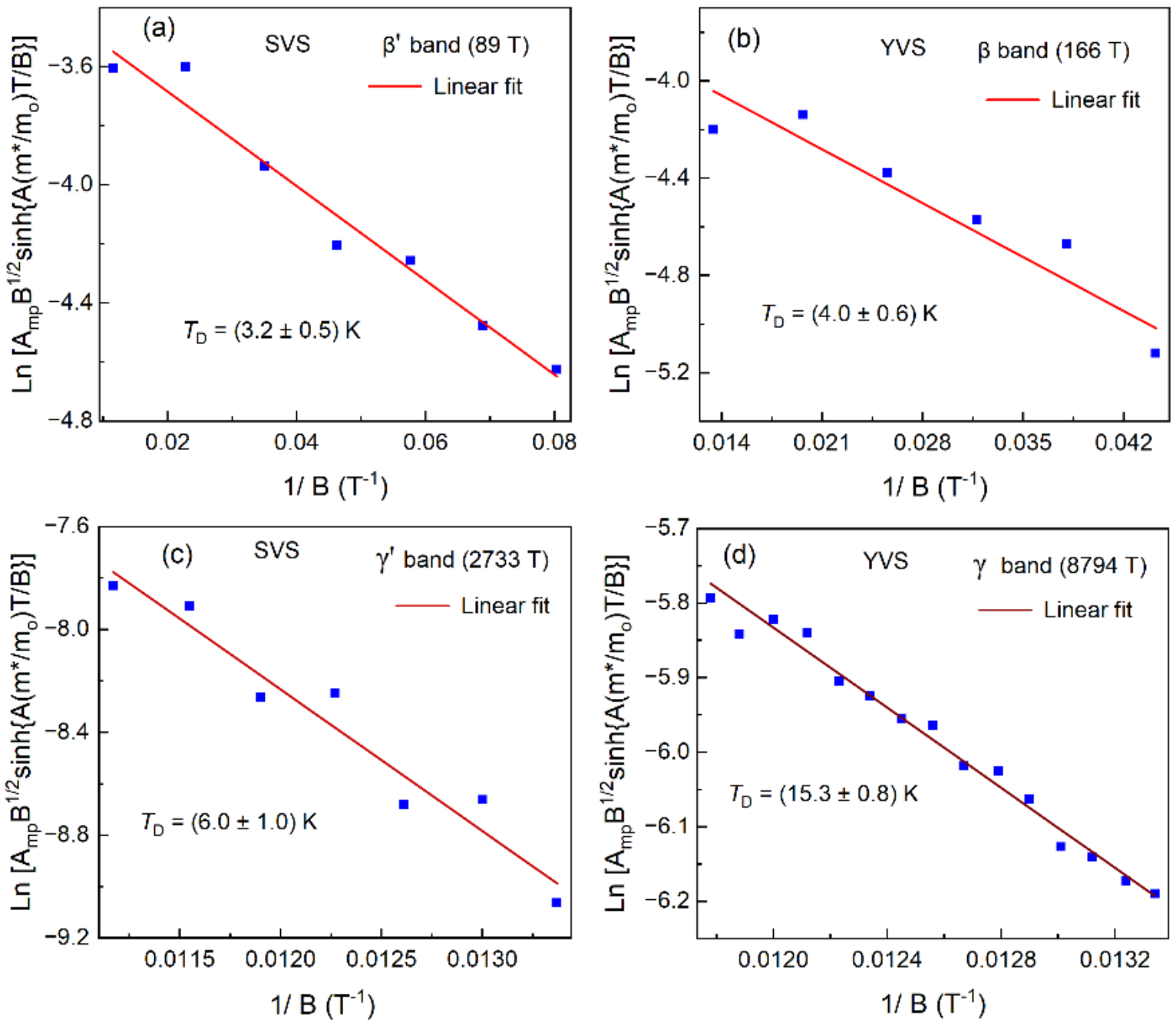

FIG. 5. Dingle plots for the $\beta'$ and $\gamma'$ bands of SVS (panels (a) and (c)) and the $\beta$ and $\gamma$ bands of YVS (panels (b) and (d)). Solid red lines are linear fits.

The phase of the oscillatory conductivity at a given frequency as given by the Lifshitz-Kosevich formalism, Eq. (1), can yield information on the Berry phase and therefore on the topological nature of the electronic state. Although Landau level fan diagrams are commonly used to determine the phase of the quantum oscillations [50], several points need consideration. Typical data sets require long extrapolations inducing uncertainty in the phase, as shown in Fig. S5 [38]. In addition, additional contributions to the phase shift of the quantum oscillations can arise from orbital moment and Zeeman coupling [64] which in general are not known. We proceed by extracting the oscillatory component of $\Delta f_{\mathrm{TDO}}$ for a specific frequency through a filtering process [65]. Fig. 6(a) displays $\Delta \mathrm{f}_{\mathrm{TDO}}$ versus $B^{-1}$ for the $\beta'$ band of SVS, isolated using a band-pass filter (75-91 T). A Landau fan diagram is then constructed by assigning the SdH oscillation minima to $N$ (the Landau level index) and maxima to $N + 1/2$ [50].

As shown in Fig. 6(b), $N(B^{-1})$ is fitted well with $N = 0.43 + F/B$, yielding a frequency of $F'_{\beta}$ = 87 T, closely matching the value obtained from the FFT spectra (Fig. 2(e)). This confirms that the filtering process for the $\beta'$ orbit retains the original signal. The intercept of this linear fit provides the Berry phase as $(\Phi_B^{\beta'}/2\pi) + \delta = 0.43$. Based on our DFT calculation above, $F'_{\beta}$ = 87 T originates from a 3D electron belly orbit, thus $\delta$ = -1/8 [52]. With this consideration, $\Phi_B^{\beta'} \sim \pi$, a non-trivial Berry phase [51]. As the charge carriers in the $\beta'$ band reach the first Landau level (LL) at 91 T, near the quantum limit, we can determine the intercept of the LL plot without extrapolating from high Landau-level indices. The resulting phase is consistent with a nontrivial Berry phase for the $\beta'$ band.

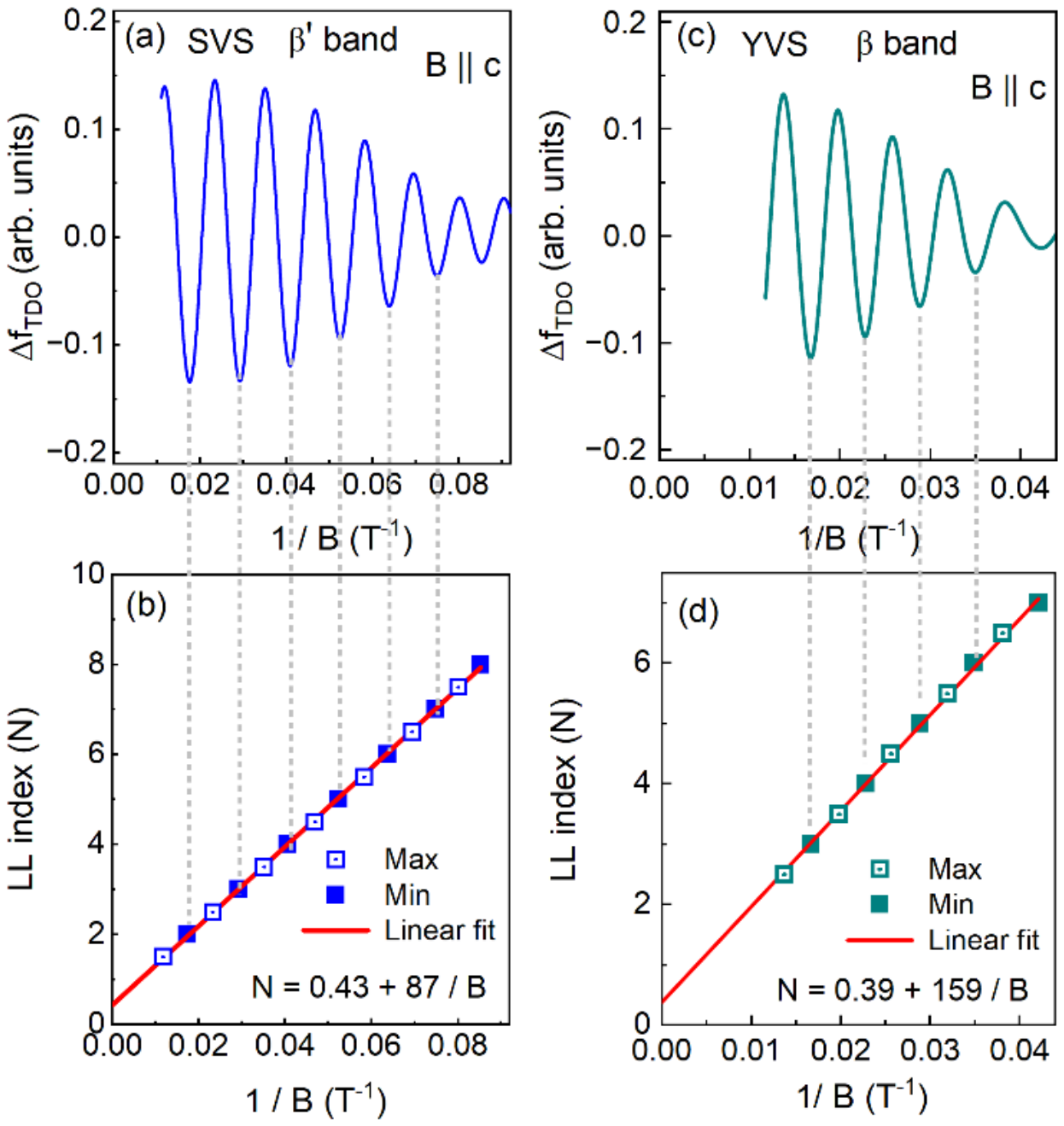

FIG. 6. (a) Oscillatory component of the TDO frequency shift, $\Delta f_{\mathrm{TDO}}$, for the $\beta'$ band of SVS plotted as a function of inverse magnetic field (1/B). (b) Landau fan diagram constructed from the data in panel (a). Panels (c) and (d) show the corresponding plots for the $\beta$ band of YVS. The solid red lines in (b) and (d) represent linear fits to the data.

Furthermore, the non-trivial Berry phase and small effective mass are consistent with a Dirac crossing near the K-point in the hexagonal BZ ((1/3,1/3,1/3) in the rhombohedral BZ) (see Fig. 3). Using the linear relativistic Dirac dispersion, $E - E_D = \hbar v_D k$, and assuming a circular orbit, we obtain the Dirac velocity, $v_D$, and the energy separation $E_F - E_D$ in terms of the measured quantities as $v_D = \sqrt{2e\hbar F}/m^*$ and $E_F - E_D = 2e\hbar F/m^*$ yielding $v_D \sim 2.4 \times 10^5$ m/s and $E_F - E_D \sim 82$ meV for the $\beta'$ band of SVS. These estimates are in good agreement with the band structure calculations above and [22, 53], as well as ARPES measurements [37]. Using a similar procedure for YVS, we extracted the oscillatory component of $\Delta f_{\mathrm{TDO}}$ for the $\beta$ band with a band-pass filter (150-180 T), Fig. 6(c, d). Fitting $N$ ($B^{-1}$) yields a frequency of $F$ = 159 T, very close to the value obtained from the FFT spectra (Fig 2(b)). The intercept of the linear fit yields the non-trivial Berry phase as $(\Phi_B^{\beta}/2\pi) = 0.52$ for $\delta$ = -1/8.

We now return to the resistivity and magnetization data shown in Fig. 1 and discuss their relation to the electronic structures shown in Figs. 3 and 4. The temperature dependence of the resistivity of YVS approaches an almost linear variation at high temperature, i.e. near room temperature, and is well described by the Bloch-Grüneisen formalism as shown in Fig. S1(c) [38]. In contrast, the resistivity of SVS displays a clear downwards-curved sub-linear temperature dependence at temperatures above the CDW transition. At the same time, the susceptibility, $\chi = M/H$, of SVS is characterized by a positive temperature derivative, $\partial\chi/\partial T > 0$, above $T_{\mathrm{CDW}}$ while for YVS it is negative in the covered temperature range, in agreement with previous reports [17, 18].

In a recent comparative study [14], it was found that Kagome materials displaying a CDW transition ($RbV_3Sb_5$, $CsV_3Sb_5$, $KV_3Sb_5$, $ScV_6Sn_6$) also show a sublinear temperature dependence of the resistivity, while those without CDW ($LuV_6Sn_6$) show a resistance that follows the conventional Bloch-Grüneisen form. One notes though that in Ref. [66] $LuV_6Sn_6$ displays a clear sublinear $R(T)$. In the study of Ref. [14], the sublinear temperature dependence was attributed to electron scattering by CDW fluctuations. However, this correlation does not appear to be universal as pressure and/or doping studies on SVS [27-29] and $Nb_6Sn_6$-based materials [18, 19] as well as the (Ti, Zr, Hf)$V_6Sn_6$ materials [30, 31] show a sublinear $R(T)$ without the occurrence of a CDW transition.

Here we argue that it is the shift of the Fermi energy through the density of states as shown in Fig. 4 that primarily drives the changes in the resistivity and susceptibility. A recent theoretical model [32] posits that the location of the vHSs with respect to the Fermi energy is the controlling parameter. In this model, the sub-linear temperature dependence of the resistivity in Kagome materials arises from a two-pocket scenario involving electron states near vHSs with a singular density of states and light electrons near Dirac points. The unconventional resistivity arises from electron-electron scattering between these pockets. The important parameter is the distance, $\Delta$, of the vHS below the Fermi energy. At temperatures such that $k_B T > \Delta$ ($k_B$ is the Boltzmann constant), an inflection point arises, followed by downwards curvature. The larger $\Delta$, the higher the temperature at which a sublinear variation is seen. Similarly, the temperature and strain dependence of the resistivity of $Sr_2RuO_4$ has been analyzed in terms of 2D vHSs [67, 68]. We note however, that these theoretical models consider vHSs with a diverging density of states, i.e., 2D, which does not arise in the materials explored here (see Fig. 4(b)). Inspection of Fig. 4(b) reveals though that the Fermi energy resides in a region of the density of states whose overall energy dependence significantly increases while progressing from YVS to LVS to SVS. This progression lines up with the occurrence of a sublinear $R(T)$. Further studies involving realistic electron-phonon coupling constants and scattering rates are required for the evaluation of whether this evolution of the density of states accounts for the experimental changes in the temperature dependence of the resistivity.

Additional information arises from the behavior of the Pauli paramagnetic susceptibility $\chi_P$. As a static thermodynamic property, $\chi_P$ is, to first order, independent of non-magnetic electron scattering and therefore allows for a simpler theoretical description. For a non-interacting electron system, $\chi_P$ is solely determined by the density of states as

$$\chi_P(T) = -\mu_B^2 \int dE \, D(E) \, (\partial f / \partial E) \tag{2}$$

where $D(E)$ is the electronic density of states, $\mu_B$ the Bohr magneton, and $f(E,T) = 1/\left(1 + e^{(E-\mu)/k_B T}\right)$ is the Fermi-Dirac distribution with chemical potential $\mu$ [69]. For a free-electron system in three dimensions, $\chi_P$ decreases weakly with increasing temperature as $\chi_P(T) = \chi_P(0)(1 - \pi^2 k_B^2 T^2 / 12 E_F^2)$ [70], caused by the smearing of the Fermi-Dirac distribution with increasing temperature. Characteristic temperature dependences of $\chi_P(T)$ can be induced by the energy dependence of the density of states. For instance, a step up (down) will induce a decreasing (increasing) $\chi_P(T)$ with increasing temperature [71]. Similarly, a peak in $D(E)$ will induce a peak-shaped $\chi_P(T)$ with an initial increase followed by a subsequent Curie-like decrease at higher temperature. The height of the peak in $\chi_P(T)$ increases as the peak in $D(E)$ approaches $E_F$ while at the same time the temperature of the $\chi_P(T)$ peak decreases. These general trends were also observed in recent Hubbard-model calculations including electron-electron interactions [72] of the effect of vHSs in 2D on the Pauli susceptibility. It has been noted though that electron correlation effects in the V-based 135 and 166-type Kagome materials are generally weak [1, 73, 74] and that therefore Eq. (2) in conjunction with DFT calculations is a reasonable starting point for the description of their electronic structure.

Here, we assume that the dominant contributions to the measured susceptibility, $\chi = M/H$, at temperatures above ~100 K are due to a Curie-Weiss term, $\chi_{CW}$, originating from magnetic impurities and/or f-electron moments [16, 75, 76] and to Pauli paramagnetism, $\chi_P$, reflecting the electronic structure, such that $\chi = \chi_{CW} + \chi_P$. The former is clearly seen in the data in Figs. 1 (c, d) as the steep increase of the magnetization at low temperatures. In general, these data do not allow us to reliably separate the temperature dependence of $\chi_P$ from $\chi_{CW}$. However, a positive slope in the measured susceptibility data is a distinguishable feature that indicates pronounced band structure effects while for a negative measured slope, the slope of $\chi_P$ can be either positive or negative depending on the size of $\chi_{CW}$.

Fig. 7 shows the paramagnetic susceptibility as calculated from Eq. (2) using the density of states data determined through the DFT calculations presented in Fig. 4. For all three materials (SVS, YVS and LVS), $\chi_P$ increases with increasing temperature at temperatures above ~100 K. This is largely caused by the steep drop in the density of states occurring near -0.1 eV. We estimate the effect due to vHSs by calculating $\chi_P$ from a density of states curve in which the vHSs have been replaced by a linear extrapolation as indicated by the dotted blue line in the inset of Fig. 4(b) for the case of LVS.

As shown in Fig. 7, the effect of vHS in YVS and SVS is rather small and the overall shape of the $\chi_P(T)$-dependence is unaltered; only in the case of LVS do qualitative changes in $\chi_P(T)$ arise as the shallow maximum in $\chi_P(T)$ at low temperatures is replaced by a continuously increasing curve in the absence of vHSs, similar to the behavior of YVS and SVS. Such shallow maximum in $\chi_P(T)$ is discernable in experimental data as a shoulder riding on top of a Curie background [14, 29] and can thus be regarded as a direct consequence of vHSs in LVS. The absence of such signature in YVS and SVS can be understood in terms of the density of states shown in Fig. 4 as the vHSs in these materials are less pronounced and further removed from the Fermi energy while the positioning of $E_F$ in-between the vHSs in LVS induces observable effects.

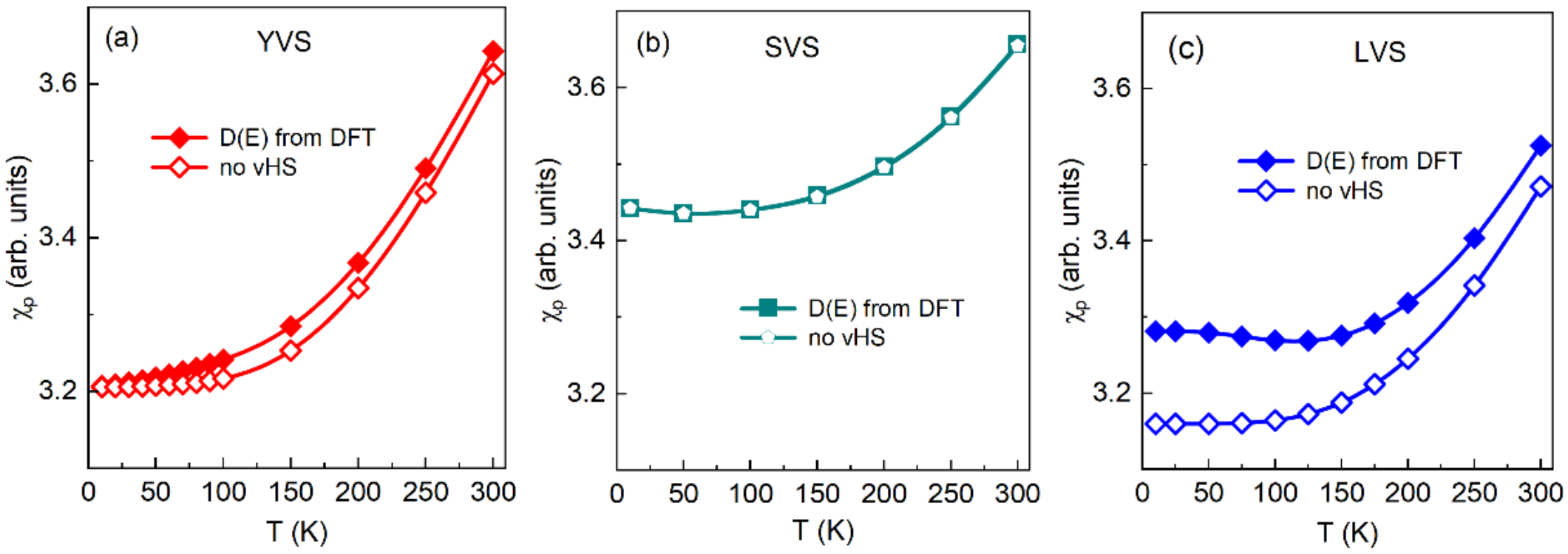

FIG. 7. Temperature dependence of the Pauli susceptibility calculated with Eq. (2) using the density of states as determined from DFT calculations (filled symbols) and for a density of states without vHSs (open symbols) constructed by a linear extrapolation, as shown by the dotted blue line in the inset of Fig. 4(b) for the case of LVS. (a) YVS, (b) SVS, (c) LVS.

The model calculations predict a positive temperature slope of $\chi_P(T)$ at temperatures above 100 K primarily originating from a steep drop in the density of states. This behavior is indeed seen experimentally in the majority of double-layer Kagome materials containing non-magnetic *A*-site ions described above. In this regard, YVS is an exception. Doping studies on $(Sc_{1-x}Lu_x)V_6Sn_6$ and $(Sc_{1-y}Y_y)V_6Sn_6$ [16, 29] reveal positive $d\chi(T)/dT$ regardless of the emergence of a CDW transition, except for the pure Y-compound. Minority phases may be present that could be superconducting at low temperatures [29] or magnetic [15] and contribute an unusually large Curie contribution that flips the sign of the temperature derivative of the measured susceptibility.

## CONCLUSION

In conclusion, we have investigated the Fermi-surface topology and electronic structure of the bilayer kagome metals SVS and YVS using high-field quantum oscillation measurements in pulsed magnetic fields up to 91 T in combination with density functional theory calculations. The comparison between these two isostructural compounds provides a unique opportunity to isolate the influence of CDW order on the electronic structure of kagome metals. In SVS, we observe clear signatures of CDW-driven Fermi surface reconstruction, including the emergence of reconstructed quantum oscillation frequencies and a substantial modification of the Fermi-surface topology. In contrast, YVS retains a large unreconstructed Fermi surface associated with the pristine vanadium kagome bands. Our results reveal that the large Fermi-surface pocket observed in YVS, with an oscillation frequency of 8.8 kT, occupies approximately 67% of the Brillouin-zone area, while the 2.7 kT orbit observed in SVS is consistent with Brillouin-zone folding induced by the CDW. The experimentally determined frequencies and cyclotron masses are in good agreement with DFT calculations as summarized in Table I. Moreover, Landau-level fan-diagram analysis performed near the quantum limit yields non-trivial Berry phases for the low-frequency orbits, providing evidence for topologically non-trivial electronic states. DFT calculations of YVS, SVS, and LVS reveal that changing the *A*-site ion amounts to a rigid band shift of the electronic structure, resulting in drastic changes in the Fermi surface topology. The Fermi energy is found to lie inside a broad minimum of the density of states (DOS) with vHSs making only a minor contribution to the DOS, consistent with the 3D nature of the electronic structure. Our results imply that the unconventional temperature dependences of the resistivity and susceptibility in SVS are primarily caused by large-scale features of the DOS, i.e., a steep drop near 0.1 eV below $E_F$, rather than vHSs or the CDW state.

**Acknowledgments:** This work was supported by the U. S. Department of Energy, Office of Science, Basic Energy Sciences, Materials Sciences and Engineering Division and in part by the U.S. Department of Energy, Office of Science, Office of Workforce Development for Teachers and Scientists (WDTS) under the Visiting Faculty Program (VFP). The authors acknowledge the support of the LNCMI-CNRS, member of the European Magnetic Field Laboratory (EMFL), for the TDO measurements at the Toulouse National Intense Magnetic Field Laboratory (LNCMI-T). DFT calculations were performed using the Carbon HPC cluster as the Center for Nanoscale Materials, a U.S. Department of Energy Office of Science User Facility, supported by the U.S. DOE, Office of Basic Energy Sciences, under Contract No. DE-AC02-06CH11357. R. C. acknowledges support from the National Science Foundation through the Centers of Research Excellence in Science and Technology (CREST) program under Award No. 2629582.

## References

[1] D. Di Sante, T. Neupert, G. Sangiovanni, R. Thomale, R. Comin, J. G. Checkelsky, I. Zeljkovic, S. D. Wilson, Kagome metals, *Rev. Mod. Physics* **98**, 015002 (2026).

[2] L. Ye, M. Kang, J. Liu, F. Von Cube, C. R. Wicker, T. Suzuki, C. Jozwiak, A. Bostwick, E. Rotenberg, D. C. Bell, L. Fu, R. Comin, and J. G. Checkelsky, Massive Dirac Fermions in a ferromagnetic kagome metal, *Nature* **555**, 638 (2018).

[3] W. S. Wang, Z. Z. Li, Y. Y. Xiang, and Q. H. Wang, Competing electronic orders on kagome lattices at van Hove filling, *Phys. Rev. B* **87**, 115135 (2013).

[4] A. Rossi, V. Ivanov, S. Sreedhar, A. L. Gross, Z. Shen, E. Rotenberg, A. Bostwick, C. Jozwiak, V. Taufour, S. Y. Savrasov, and I. M. Vishik, Electronic structure and topology

across $T_C$ in the magnetic Weyl semimetal $Co_3Sn_2S_2$, *Phys. Rev. B* **104**, 155115 (2021).

[5] J. X. Yin, W. Ma, T. A. Cochran, X. Xu, S. S. Zhang, H. J. Tien, N. Shumiya, G. Cheng, K. Jiang, B. Lian *et al*., Quantum-limit chern topological magnetism in $TbMn_6Sn_6$, *Nature* **583**, 533 (2020).

[6] N. J. Ghimire, R. L. Dally, L. Poudel, D. C. Jones, D. Michel, N. Thapa Magar, M. Bleuel, M. A. McGuire, J. S. Jiang, J. F. Mitchell, J. W. Lynn, and I. I. Mazin, Competing magnetic phases and fluctuation-driven scalar spin chirality in the kagome metal $YMn_6Sn_6$, *Sci. Adv*. **6**, eabe2680 (2020).

[7] S. D. Wilson and B. R. Ortiz, $AV_3Sb_5$ kagome superconductors, *Nat. Rev. Mater*. **9**, 420 (2024).

[8] B. R. Ortiz, L. C. Gomes, J. R. Morey, M. Winiarski, M. Bordelon, J. S. Mangum, I. W. H. Oswald, J. A. Rodriguez-Rivera, J. R. Neilson, S. D. Wilson, E. Ertekin, T. M. McQueen, and E. S. Toberer, New kagome prototype materials: Discovery of $KV_3Sb_5$, $RbV_3Sb_5$, and $CsV_3Sb_5$, *Phys. Rev. Mater*. **3**, 094407 (2019).

[9] Y. Hu, X. Wu, B. R. Ortiz, S. Ju, X. Han, J. Ma, N. C. Plumb, M. Radovic, R. Thomale, S. D. Wilson, A. P. Schnyder, and M. Shi, Rich nature of van Hove singularities in kagome superconductor $CsV_3Sb_5$, *Nat. Commun*. **13**, 2220 (2022).

[10] M. Kang, S. Fang, J. K. Kim, B. R. Ortiz, S. H. Ryu, J. Kim, J. Yoo, G. Sangiovanni, D. Di Sante, B. G. Park, C. Jozwiak, A. Bostwick, E. Rotenberg, E. Kaxiras, S. D. Wilson, J. H. Park, and R. Comin, Twofold van Hove singularity and origin of charge order in topological kagome superconductor $CsV_3Sb_5$, *Nat. Phys*. **18**, 301 (2022).

[11] S. Y. Yang, Y. Wang, B. R. Ortiz, D. Liu, J. Gayles, E. Derunova, R. Gonzalez-Hernandez, L. Šmejkal, Y. Chen, S. S. P. Parkin, S. D. Wilson, E. S. Toberer, T. McQueen, and M. N. Ali, Giant, unconventional anomalous Hall effect in the metallic frustrated magnet candidate, $KV_3Sb_5$, *Sci. Adv*. **6**, eabb6003 (2020).

[12] F. H. Yu, T. Wu, Z. Y. Wang, B. Lei, W. Z. Zhuo, J. J. Ying, and X. H. Chen, Concurrence of Anomalous Hall Effect and Charge Density Wave in a Superconducting topological kagome metal, *Phys. Rev. B* **104**, L041103 (2021).

[13] R. Chapai, M. Leroux, V. Oliviero, D. Vignolles, N. Bruyant, M. P. Smylie, D. Y. Chung, M. G. Kanatzidis, W. K. Kwok, J. F. Mitchell, U. Welp, Magnetic breakdown and topology in the kagome superconductor $CsV_3Sb_5$ under high magnetic field, *Phys. Rev. Lett*. **130**, 126401 (2023).

[14] S. Mozaffari, W. R. Meier, R. P. Madhogaria, N. Peshcherenko, S. H. Kang, J. W. Villanova, H. W. S. Arachchige, G. Zheng, Y. Zhu, K. W. Chen, K. Jenkins, D. Zhang, A. Chan, L. Li, M. Yoon, Y. Zhang, and D. G. Mandrus, Universal sublinear resistivity in vanadium kagome materials hosting charge density waves, *Phys. Rev. B* **110**, 035135 (2024).

[15] G. Pokharel, S. M. L. Teicher, B. R. Ortiz, P. M. Sarte, G. Wu, S. Peng, J. He, R. Seshadri, and S. D. Wilson, Electronic properties of the topological kagome metals $YV_6Sn_6$ and $GdV_6Sn_6$, *Phys. Rev. B* **104**, 235139 (2021).

[16] G. Pokharel, B. R. Ortiz, L. Kautzsch, S. J. Gomez Alvarado, K. Mallayya, G. Wu, E.-A.

Kim, J. P. C. Ruff, S. Sarker, S. D. Wilson, Frustrated charge order and cooperative distortions in $ScV_6Sn_6$, *Phys. Rev. Mat.* 7, 104201 (2023).

[17] H. W. S. Arachchige, W. R. Meier, M. Marshall, T. Matsuoka, R. Xue, M. A. McGuire, R. P. Hermann, H. Cao, and D. Mandrus, Charge density wave in kagome lattice intermetallic $ScV_6Sn_6$, *Phys. Rev. Lett.* **129**, 216402 (2022).

[18] B. R. Ortiz, W. R. Meier, G. Pokharel, J. Chamorro, F. Yang, S. Mozaffari, *et al.*, Stability frontiers in the $AM_6X_6$ kagome metals: The $LnNb_6Sn_6$ (Ln: Ce-Lu, Y) family and density-wave transition in $LuNb_6Sn_6$, *J. Am. Chem. Soc.* **147**, 5279 (2025).

[19] K. Avers, P. Sobel, L. Joyce, J. Dans, P. Saraf, R. Kumar, S. Saha, P. Zavalij, J. P. Paglione, Quantum oscillations and Dirac dispersion in tunable kagome lattice $Lu_{1-y}Y_y(Nb_{1-x}Ta_x)_6Sn_6$, arXiv:2606.21694v1.

[20] F. Z. Yang, X. Huang, H. Tan, A. Kundu, S. Kim , M. Thinel, J. Ingham, A. Rajapitamahuni, Y. Q. Cai , C. Nelson , E. Vescovo , W. R. Meier , D. Mandrus , B. R. Ortiz, A. N. Pasupathy, B. Yan, H. Miao, Fermi-surface driven frustrations in charge ordered kagome metal $LuNb_6Sn_6$, *Phys. Rev. B* **112**, 245113 (2025).

[21] T. Beekmann, C. Kaufmann Ribeiro, K. Shtefiienko, J. Yan, B. R. Ortiz, C. A. Mizzi, Keshav Shrestha, Fermiology of the kagome compound $LuNb_6Sn_6$ probed by de Haas–van Alphen oscillations, arXiv:2607.15248v1.

[22] G. Zheng, Y. Zhu, S. Mozaffari, N. Mao, K.-W. Chen, K. Jenkins, D. Zhang, A. Chan, H. W. S. Arachchige, R. P. Madhogaria, M. Cothrine, W. R. Meier, Y. Zhang, D. Mandrus, L. Li, Quantum oscillations evidence for topological bands in kagome metal $ScV_6Sn_6$, *J. Phys. Condens. Matter* **36**, 215501 (2024).

[23] J. M. DeStefano, E. Rosenberg, O. Peek, Y. Lee, Z. Liu, Q. Jiang, L. Ke, and J. H. Chu, Pseudogap behavior in charge density wave kagome material $ScV_6Sn_6$ revealed by magnetotransport measurements, *Npj Quantum Mater*. **8**, 65 (2023).

[24] K. Shrestha, B. Regmi, G. Pokharel, S. G. Kim, S. D. Wilson, D. E. Graf, B. A. Magar, C. Phillips, and T. Nguyen, Electronic properties of kagome metal $ScV_6Sn_6$ using high-field torque magnetometry, *Phys. Rev. B* **108**, 245119 (2023).

[25] E. Rosenberg, J. M. Destefano, Y. Lee, C. Hu, Y. Shi, D. Graf, S. M. Benjamin, L. Ke, and J. H. Chu, Probing the van Hove singularity of the kagome metal $YV_6Sn_6$ through quantum oscillations, *Phys. Rev. B* **110**, 035119 (2024).

[26] K. Shtefiienko, C. Phillips, S. Mozaffari, R. P. Madhogaria, W. R. Meier, D. G. mandrus, D. E. Graf, K. Shrestha, Electronic structure of $YV_6Sn_6$ probed by deHaas-van Alphen oscillations and density functional theory, *APL Quantum* 2, 016118 (2025).

[27] C. Yi, X. Feng, N. Kumar, Claudia Felser, C. Shekhar, Tuning charge density wave of kagome metal $ScV_6Sn_6$, *New J. Phys*. **26**, 052001 (2024).

[28] X. Zhang, J. Hou, W. Xia, Z. Xu, P. Yang, A. Wang, Z. Liu, J. Shen, H. Zhang, X. Dong, Y. Uwatoko, J. Sun, B. Wang, Y. Guo, J. Cheng, Destabilization of the Charge Density Wave and the Absence of Superconductivity in $ScV_6Sn_6$ under High Pressures up to 11 GPa, *Materials* **15**, 7372 (2022).

[29] W. R. Meier, R. P. Madhogaria, S. Mozaffari, M. Marshall, D. E. Graf, M. A. McGuire,

H. W. S. Arachchige, C. L. Allen, J. Driver, H. Cao, D. Mandrus, Tiny Sc Allows the Chains to Rattle: Impact of Lu and Y Doping on the Charge-Density Wave in $ScV_6Sn_6$, *J. Am. Chem. Soc*. **145**, 20943 (2023).

[30] M. He, X. Xu, D. Li, Q. Zeng, Y. Liu, H. Zhao, S. Zhou, J. Zhou, Z. Qu, Quantum oscillations in the kagome metals $(Ti,Zr,Hf)V_6Sn_6$ at Van Hove filling, *Phys. Rev*. B **109**, 155117 (2024).

[31] Y. Deng, M. Cheng, L. Liu, N. Zhou,Y. Zhao, R. Lan, Y. Pan, W. Song, Y. Han, X. Zhu, X. Luo, Y. Sun, Anisotropy of linear magnetoresistance in the kagome metal $ZrV_6Sn_6$, *Phys. Rev.* B **112**, 195119 (2025).

[32] N. Peshcherenko, M. Ning, C. Felser, and Y. Zhang, Sublinear transport in kagome metals from the interplay of Dirac cones and van Hove singularities, *Nat. Commun*. **16**, 11056 (2025).

[33] T. Coffey, Z. Bayindir, J. F. DeCarolis, M. Bennett, G. Esper, and C. C. Agosta, Measuring radio frequency properties of materials in pulsed magnetic fields with a tunnel diode oscillator, *Rev. Sci. Instrum*. **71**, 4600 (2000).

[34] L. Drigo, F. Durantel, A. Audouard and G. Ballon, Tunnel diode oscillator-based measurement of quantum oscillations amplitude in pulsed high magnetic fields: a quantitative field-dependent study, *Eur. Phys. J. Appl. Phys*. **52**, 10401 (2010).

[35] R. Battesti, J. Beard, S. Böser, N. Bruyant, D. Budker, S. A. Crooker, E. J. Daw *et al*., High magnetic fields for fundamental physics. *Phys. Rep.* **765** 39 (2018).

[36] S. G. Gevorgyan, T. Kiss, Highly sensitive open-flat coil magnetometer of the λ(H, T) measurements in plate-like high-$T_c$ cuprates, *Rev. Sci. Instrum.* **71**, 1488 (2000).

[37] Y.-C.Yang, S. Cho, T. R. Li, X. Q. Liu, Z. T. Liu, Z. C. Jiang, J. Y. Ding, W. Xia, Z. C. Tao, J. Y. Liu *et al*., Unveiling the charge density wave mechanism in vanadium-based bi-layered kagome metals, *NPG Asia Materials* **16**, 46 (2024).

[38] See Supplemental Material for crystal structure and refinement, Bloch–Grüneisen fits to the resistivity, details of pulsed-field TDO measurements and quantum oscillation analysis, and the electronic structure and Fermi surface of $LuV_6Sn_6$. The Supplemental Material also contains Refs. [33–36].

[39] G. Kresse, J. Furthmüller, Efficient Iterative Schemes For ab Initio total-Energy Calculations Using a Plane-Wave Basis Set. *Phys. Rev. B* **54**, 11186 (1996).

[40] G. Kresse, D. Joubert, From Ultrasoft Pseudopotentials to the Projector Augmented-Wave Method. *Phys. Rev. B* **59**, 1775 (1999).

[41] J. P. Perdew, A. Ruzsinszky, G. I. Csonka, O. A. Vydrov, G. E. Scuseria, L.A. Constantin, X. Zhou, K. Burke, Restoring the Density-Gradient Expansion for Exchange in Solids and Surfaces. *Phys. Rev. Lett.* **100**, 136406 (2008).

[42] V. Wang, N. Xu, J.-C. Liu, G. Tang, W.-T. Geng, VASPKIT: A User-Friendly Interface Facilitating High-Throughput Computing and Analysis Using VASP Code. *Computer Physics Communications* **267**, 108033 (2021).

[43] M. Kawamura, FermiSurfer: Fermi-Surface Viewer Providing Multiple Representation

Schemes. *Comput. Phys Commun.* **239**, 197 (2019).

[44] S. P. Ong, W. D. Richards, A. Jain, G. Hautier, M. Kocher, S. Cholia, D. Gunter, V. L. Chevrier, K. A. Persson, G. Ceder, Python Materials Genomics (Pymatgen): A Robust, Open-Source Python Library for Materials Analysis. *Computational Materials Science* **68**, 314 (2013).

[45] P. M. C. Rourke, S. R. Julian, Numerical Extraction of de Haas–van Alphen Frequencies from Calculated Band Energies. *Comput. Phys. Commun.* **183**, 324 (2012).

[46] A. E. Koshelev, R. Chapai, D. Y. Chung, J. F. Mitchell, and U. Welp, Origin of anomalous magnetotransport in kagome superconductors $AV_3Sb_5$ (A= K, Rb, Cs), *Phys. Rev. B* **110**, 024512 (2024).

[47] X. Huang, C. Guo, C. Putzke, M. Gutierrez-Amigo, Y. Sun, M. G. Vergniory, I. Errea, D. Chen, C. Felser, and P. J. W. Moll, Three-Dimensional Fermi Surfaces from Charge Order in Layered $CsV_3Sb_5$, *Phys. Rev. B* **106**, 064510 (2022).

[48] Y. Wu, Q. Wang, X. Zhou, J. Wang, P. Dong, J. He, Y. Ding, B. Teng, Y. Zhang, Y. Li, C. Zhao, H. Zhang, J. Liu, Y. Qi, K. Watanabe, T. Taniguchi, and J. Li, Nonreciprocal Charge Transport in Topological Kagome Superconductor $CsV_3Sb_5$, *Npj Quantum Mater*. **7**, 105 (2022).

[49] D. Shoenberg, *Magnetic Oscillations in Metals* (Cambridge University Press, Cambridge 2009).

[50] Y. Ando, Topological insulator, *J. Phys. Soc. Jpn.* **82**, 102001 (2013).

[51] G. P. Mikitik and Y. V. Sharlai, Manifestation of Berry’s Phase in Metal Physics, *Phys. Rev. Lett.* **82**, 2147 (1999).

[52] C. Li, C. M. Wang, B. Wan, X. Wan, H. -Z. Lu, X. C. Xie, Rules for phase shifts of quantum oscillations in topological nodal-line semimetals, *Phys. Rev. Lett.* **120**,146602 (2018).

[53] C. Yi, X. Feng, N. Mao, P. Yanda, S. Roychowdhury, Y. Zhang, C. Felser, and C. Shekhar, Quantum oscillations revealing topological band in kagome metal $ScV_6Sn_6$, *Phys. Rev. B* **109**, 035124 (2024).

[54] C. Dhital, G. Pokharel, B. Wilson, I. Kendrick, M. M. Asmar, D. Graf, J. Guerrero-Sanchez, R. Gonzalez-Hernandez, and S. D. Wilson, Fermi Surface of the Magnetic Kagome Compound $GdV_6Sn_6$ Investigated Using de Haas-van Alphen Oscillations, *Phys. Rev. B* **109**, 235145 (2024).

[55] C. Phillips, K. Shtefiienko, S. Mozaffari, R. P. Madhogaria, W. R. Meier, A. F. Savvidou, B. W. Casas, L. Balicas, D. G. Mandrus, D. E. Graf, K. Shrestha, Electrical transport and torque magnetometry studies of the Kagome compound $LuV_6Sn_6$ under high magnetic fields, *Phys. Rev*. B 111, 155136 (2025).

[56] Y. Xiao, Q. Duan, X. Xu, Z. Li, S. Guo, H. Tan, R. Zhong, Kagome Metal $GdNb_6Sn_6$: A 4d Playground for Topological Magnetism and Electron Correlations, *Phys. Rev*. B 111, 205103 (2025).

[57] F. Bassani, G. Pastori Parravicini, *Electronic States and Optical Transitions in Solids*,

Pergamon Press (1975).

[58] H. Tan, Y. Jiang, G. T. McCandless, J. Y. Chan, B. Yan, Three-dimensional higher-order saddle-point-induced flatbands in Co-based kagome metals, *Phys. Rev. Res*. **6**, 043132 (2024).

[59] D. Vignolle, A. Audouard, L. Brossard, S. Pesotskii, R. Lyobovskii, M. Nardone, E. Haanappel, R. Lyubovskaya, Magnetic oscillations in the 2D network of compensated coupled orbits of the organic metal $(BEDT\text{-}TTF)_8Hg_4Cl_{12}(C_6H_5Br)_2$, *Eur. Phys. J. B* **31**, 53 (2003).

[60] C. Proust, A. Audouard, L. Brossard, S. Pesotskii, R. Lyubovskii, and R. Lyubovskaya, Competing types of quantum oscillations in the two-dimensional organic conductor $(BEDT\text{-}TTF)_8Hg4Cl_{12}(C_6H_5Cl)_2$, *Phys. Rev. B* **65**, 155106 (2002).

[61] N. Harrison, J. Caulfield, J. Singleton, P. H. P. Reinders, F. Herlach, W. Hayes, M. Kurmoo, P. Day, Magnetic breakdown and quantum interference in the quasi-two-dimensional superconductor in high magnetic fields, *J. Phys.: Condens. Matter* **8**, 5415 (1996).

[62] V. Leeb, N. Huber, C. Pfleiderer, J. Knolle, M. A. Wilde, A field guide to non-Onsager quantum oscillations in metals, *Adv. Physics Res*. **4**, 2400134 (2025).

[63] R. G. Chambers, Magnetic breakdown in real metals, *Proc. Phys. Soc*. 88, 701 (1966).

[64] A. Alexandradinata and L. Glazman, Fermiology of topological metals, *Annu. Rev. Condens. Matter Phys*. **14**, 261 (2023).

[65] R. Chapai, G. Peterson, M. P. Smylie, X. L. Chen, J. S. Jiang, David Graf, J. F. Mitchell, U. Welp, Fermi surface topology and magnetotransport properties of superconducting $Pd_3Bi_2Se_2$, *Phys. Rev. B* **110**, 075152 (2024).

[66] K. Guo, J. Ye, S. Guan, S. Jia, Triangular Kondo lattice in $YbV_6Sn_6$ and its quantum critical behavior in a magnetic field, *Phys. Rev. B* **107**, 205151 (2023).

[67] M. E. Barber, A. S. Gibbs, Y. Maeno, A. P. Mackenzie, C. W. Hicks, Resistivity in the Vicinity of a van Hove Singularity: $Sr_2RuO_4$ under Uniaxial Pressure, *Phys. Rev. Lett.* **120**, 076602 (2018).

[68] F. Herman, J. Buhmann, M. H. Fischer, M. Sigrist, Deviation from Fermi-liquid transport behavior in the vicinity of a Van Hove singularity, *Phys. Rev. B* **99**, 184107 (2019).

[69] N. W. Ashcroft and N. D. Mermin, Solid State Physics (Saunders Company, 1976).

[70] E. C. Stoner, Temperature Dependence of the Free Electron Susceptibility, *Proc. Roy. Soc.* (London) A **152**, 672 (1935).

[71] W. R. Meier, M.-H. Du, S. Okamoto, N. Mohanta, A. F. May, M. A. McGuire, C. A. Bridges, G. D. Samolyuk, B. C. Sales, Flat bands in the CoSn-type compounds, *Phys. Rev. B* **102**, 075148 (2020).

[72] R. Nourafkan, S. Acheche, Temperature dependence of the NMR Knight shift in pnictides: Proximity to a van Hove singularity, *Phys. Rev. B* **98**, 161116(R) (2018).

[73] T. Yu, J. Lai, X. Liu, P. Liu, X.-Q. Chen, Y. Sun, Magnetism and weak electronic correlations in the kagome metal $ScV_6Sn_6$, *Phys. Rev. B* **109**, 195145 (2024).

[74] M. Liu, Z. wang, J.-J. Zhou, Weak electronic correlations in the kagome superconductor $AV_3Sb_5$ (A = K, Rb, Cs), *Phys. Rev. B* **105**, 235130 (2022).

[75] J. Lee, E. Mun, Anisotropic magnetic property of single crystals $RV_6Sn_6$ (R = Y, Gd - Tm, Lu), *Phys. Rev. Mat*. **6**, 083401 (2022).

[76] X. Zhang, Z. Liu, Q. Cui, Q. Guo, N. Wang, L. Shi, H. Zhang, W. Wang, X. Dong, J. Sun, Z. Dun, J. Cheng, Electronic and magnetic properties of intermetallic kagome magnets $RV_6Sn_6$ (R = Tb - Tm), *Phys. Rev. Mat*. **6**, 105001 (2022).

# Supplemental Materials

# Fermi surface topology of bilayer kagome metals $AV_6Sn_6$ (A = Sc, Y) revealed by high-field quantum oscillations up to 91 T

Ramakanta Chapai,[1] Gordon Peterson,[2] Destiny Davis,[1] Maxime Leroux,[3] David Vignolles,[3] Hengdi Zhao,[4] D. Y. Chung,[4] J. F. Mitchell,[4] and Ulrich Welp[4]

[1]*Department of Physics, Norfolk State University, Norfolk, VA 23504, USA*
[2]*Department of Chemistry, Haverford College, Haverford, PA 19041, USA*
[3]*LNCMI-EMFL, CNRS UPR3228, Univ. Grenoble Alpes, Univ. Toulouse, INSA-T, Grenoble and Toulouse, France*
[4]*Materials Science Division, Argonne National Laboratory, Lemont, IL 60439, USA*

## Basic characterization

### Crystal structure and structural refinement

**Table 1 Crystal data and structure refinement for $ScV_6Sn_6$.**

| | |
|---|---|
| Empirical formula | $ScV_6Sn_6$ |
| Formula weight | 1062.74 |
| Temperature/K | 296.15 |
| Crystal system | hexagonal |
| Space group | P6/mmm |
| a/Å | 5.47710(14) |
| b/Å | 5.47710(14) |
| c/Å | 9.1786(3) |
| α/° | 90 |
| β/° | 90 |
| γ/° | 120 |
| Volume/$Å^3$ | 238.456(14) |
| Z | 1 |
| $\rho_{calc,}$ $g/cm^3$ | 7.401 |
| $\mu/mm^{-1}$ | 21.564 |
| F(000) | 459.0 |
| Crystal size/$mm^3$ | 0.151 × 0.096 × 0.087 |
| Radiation | MoKα (λ = 0.71073) |
| 2Θ range for data collection/° | 8.594 to 66.348 |
| Index ranges | $-8 \leq h \leq 8$, $-8 \leq k \leq 8$, $-14 \leq l \leq 14$ |
| Reflections collected | 13158 |
| Independent reflections | 236 [$R_{int} = 0.0483$, $R_{sigma} = 0.0097$] |
| Data/restraints/parameters | 236/0/15 |
| Goodness-of-fit on $F^2$ | 1.413 |
| Final R indexes [I>=2σ (I)] | $R_1 = 0.0143$, $wR_2 = 0.0430$ |
| Final R indexes [all data] | $R_1 = 0.0145$, $wR_2 = 0.0438$ |
| Largest diff. peak/hole/$eÅ^{-3}$ | 1.14/-1.51 |

**Table 2 Crystal data and structure refinement for $YV_6Sn_6$.**

| | |
|---|---|
| Empirical formula | $YV_6Sn_6$ |
| Formula weight | 1106.69 |
| Temperature/K | 273.15 |
| Crystal system | hexagonal |
| Space group | P6/mmm |
| a/Å | 5.52410(10) |
| b/Å | 5.52410(10) |
| c/Å | 9.1854(2) |
| α/° | 90 |
| β/° | 90 |
| γ/° | 120 |
| Volume/$Å^3$ | 242.746(10) |
| Z | 1 |
| $\rho_{calc}$g/$cm^3$ | 7.570 |
| μ/$mm^{-1}$ | 26.431 |
| F(000) | 477.0 |
| Crystal size/$mm^3$ | 0.201 × 0.095 × 0.091 |
| Radiation | MoKα (λ = 0.71073) |
| 2Θ range for data collection/° | 4.434 to 80.604 |
| Index ranges | -10 ≤ h ≤ 10, -10 ≤ k ≤ 10, -16 ≤ l ≤ 16 |
| Reflections collected | 12897 |
| Independent reflections | 363 [$R_{int}$ = 0.0578, $R_{sigma}$ = 0.0180] |
| Data/restraints/parameters | 363/0/15 |
| Goodness-of-fit on $F^2$ | 1.274 |
| Final R indexes [I>=2σ (I)] | $R_1$ = 0.0186, $wR_2$ = 0.0387 |
| Final R indexes [all data] | $R_1$ = 0.0191, $wR_2$ = 0.0389 |
| Largest diff. peak/hole /e $Å^{-3}$ | 3.35/-1.32 |

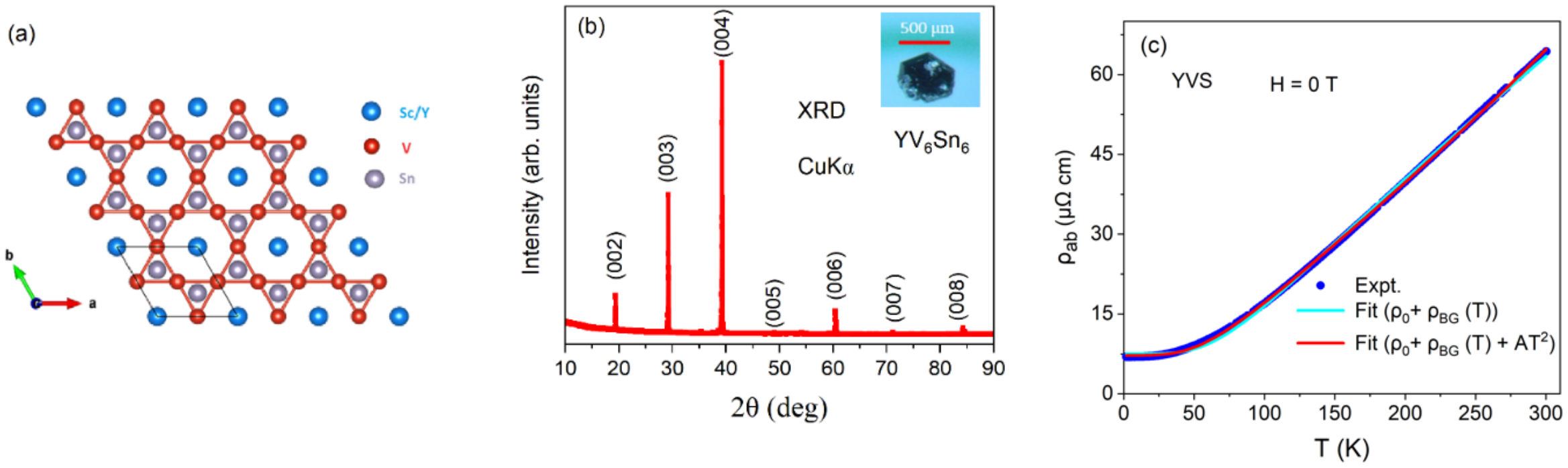

FIG. S1. (a) Top and side views of the crystal structure of $AV_6Sn_6$ ($A$ = Sc, Y), highlighting the V-based kagome lattice (upper) and the bi-layer stacking within the hexagonal unit cell (lower). (b) Room-temperature XRD pattern of $YV_6Sn_6$ indexed in space group $P_6/mmm$. The dominance of (00l) reflections confirms that the largest naturally grown surface corresponds to the ab-plane. Inset: optical image of a representative YVS single crystal showing overall hexagonal morphology. (c) Temperature dependence of the in-plane resistivity $\rho_{ab}(T)$ of YVS. Solid lines are fits using the Bloch–Grüneisen model with and without an additional $AT^2$ term.

## Bloch–Grüneisen fit analysis of the electrical resistivity

To gain insight into the dominant scattering mechanisms governing charge transport in YVS we analyzed the temperature dependence of the electrical resistivity using the Bloch–Grüneisen (BG) formalism. The BG model describes the contribution of electron–phonon scattering to the electrical resistivity and is given by

$$\rho(T) = \rho_0 + B\left(\frac{T}{\Theta_D}\right)^5 \int_0^{\Theta_D/T} \frac{x^5}{(e^x - 1)(1 - e^{-x})}\, dx,$$

where $\rho_0$ is the residual resistivity arising from static disorder and defects, $B$ is a coupling constant related to the electron–phonon interaction strength, and $\Theta_D$ is the Debye temperature. As shown in Fig. S1(c), the experimental resistivity data are well described by the BG model over the entire measured temperature range, yielding $\rho_0 = 7.51\ \mu\Omega\mathrm{cm}$ and $\Theta_D = 416\ \mathrm{K}$.

## TDO measurements in pulsed fields

Quantum oscillation measurements using the Tunnel Diode Oscillator (TDO) technique [33-36] were performed at the pulsed-field facility in the Toulouse National Intense Magnetic Field Laboratory (LNCMI-T) CNRS. Single crystal samples with typical dimensions of ~ 100x100x50 $\mu m^3$ were placed on a spiral-like flat copper coil that is part of the TDO circuit, resonating at a frequency near $f$~25 MHz. A change in the resonance frequency results from a change of the electromagnetic skin depth, $\delta = \sqrt{\rho/\pi\mu_0 f}$. Thus, oscillations seen in the TDO frequency represent Shubnikov-de Haass oscillations of the resistivity $\rho$. A high-speed data acquisition system was used to digitize the signal. Analysis based on Fast Fourier Transform of the data was used to extract the spectrum of oscillation frequencies. Here, we present data on the down-sweep which has lower d*B*/dt (see Fig. S2(a)) and therefore affords better thermalization of the sample. The experimental data (blue, Fig. S2(b,d)) are fitted with a polynomial (red line, Fig. S2(b,d)) which is then subtracted from the experimental data.

The background signal for the SVS measurements undergoes a rather abrupt upturn near 80 T (see the inset of Fig. S2(d)) on increasing as well as on decreasing applied field. A quantum oscillation at a frequency of about 89 T produces a broad field variation of the TDO signal when plotted as function of $B$ (rather than $1/B$) with minima and maxima near 60 T and 90 T, respectively. This variation is difficult to separate from the high-field background variationatt shown in Fig. S2(d) thereby inducing spurious oscillation amplitudes. For this reason, we analyze the 89-T oscillation by subtracting a fourth order polynomial from the measured data in the field range below 80 T as shown in Fig. S2(e) for various temperatures. Similarly, since the oscillations at 2733 T appear only in fields above 65 T, we applied a fourth order fit to the high-field data only in order to reveal the oscillatory component as shown in the inset of Fig. S2(e).

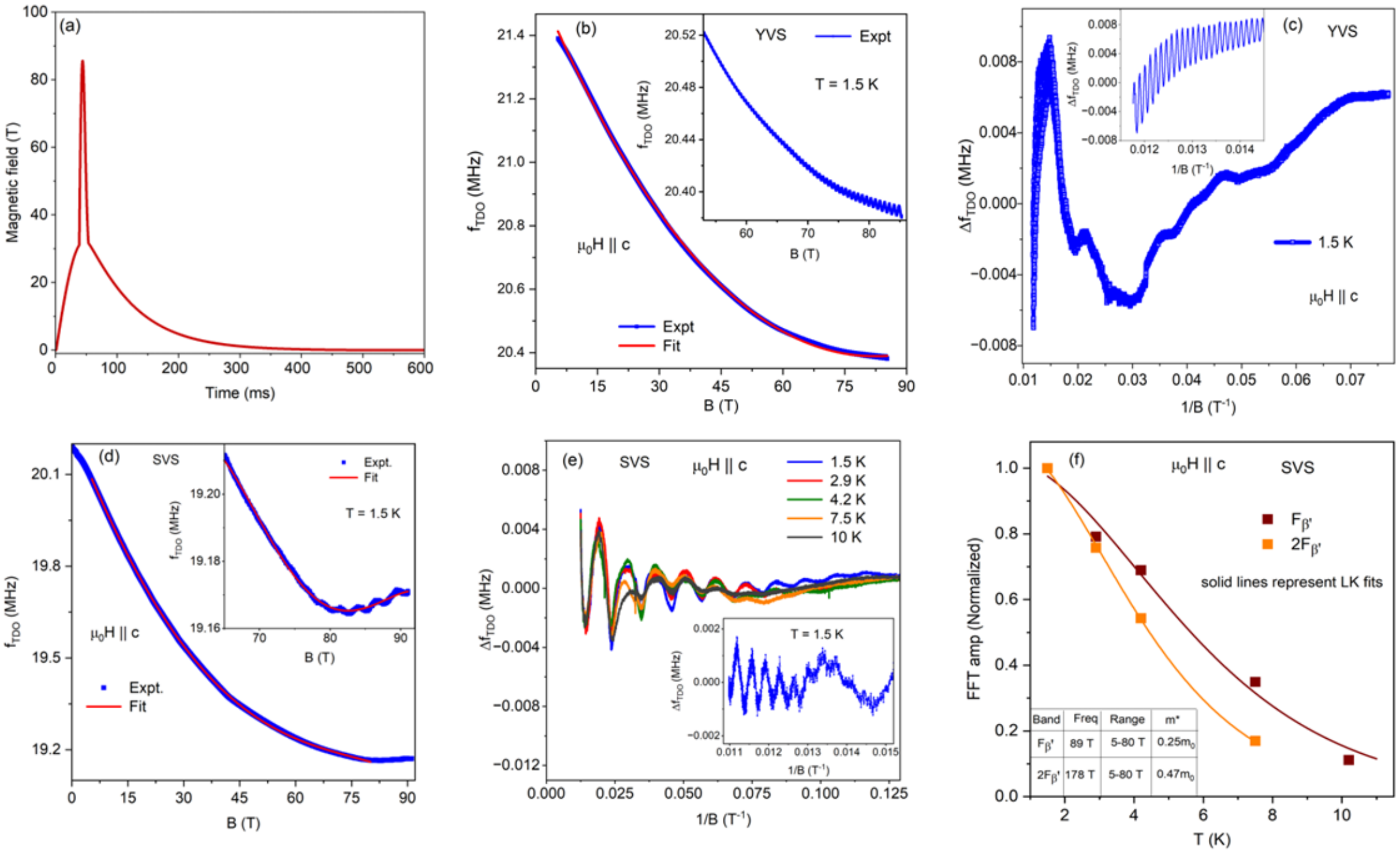

| Band | Freq | Range | m* |
|---|---|---|---|
| $F_{\beta'}$ | 89 T | 5-80 T | $0.25m_0$ |
| $2F_{\beta'}$ | 178 T | 5-80 T | $0.47m_0$ |

FIG. S2. (a) A representative measured magnetic field versus time profile of the 90-T pulsed magnet at LNCMI-EMFL Toulouse. (b) Field dependence of the TDO frequency of YVS at 1.5 K. The red curve is a third order polynomial fit to the data. Inset: $f_{TDO}(B)$ above 55 T, highlighting the onset of high-frequency quantum oscillations with a frequency of 8794 T. (c) Field dependence of the TDO frequency of YVS at 1.5 K after subtracting the third order polynomial as non-oscillatory background and plotted as a function of inverse field. (d) Field dependence of the TDO frequency of SVS at 1.5 K. The red curve is a fourth order polynomial fit to the data up to 80 T. Inset: $f_{TDO}(B)$ above 65 T, highlighting the onset of high-frequency quantum oscillations at 2733 T in applied fields. The red curve is a fourth order polynomial fit to the data up to 91T. (e) Field dependence of the TDO frequency at indicated temperatures after subtracting a fourth order polynomial as non-oscillatory background and plotted as a function of inverse field. The oscillations at frequency $F_{\beta'}$ = 89 T are clearly seen. The inset shows a zoom-in of the superimposed 2733-T oscillations. (f) Temperature dependence of the FFT amplitudes of the $\beta'$ band and its $2^{nd}$ harmonics. Solid lines are LK fits used to determine the effective masses as listed in the inset.

## Fermi surface of SVS in the CDW phase

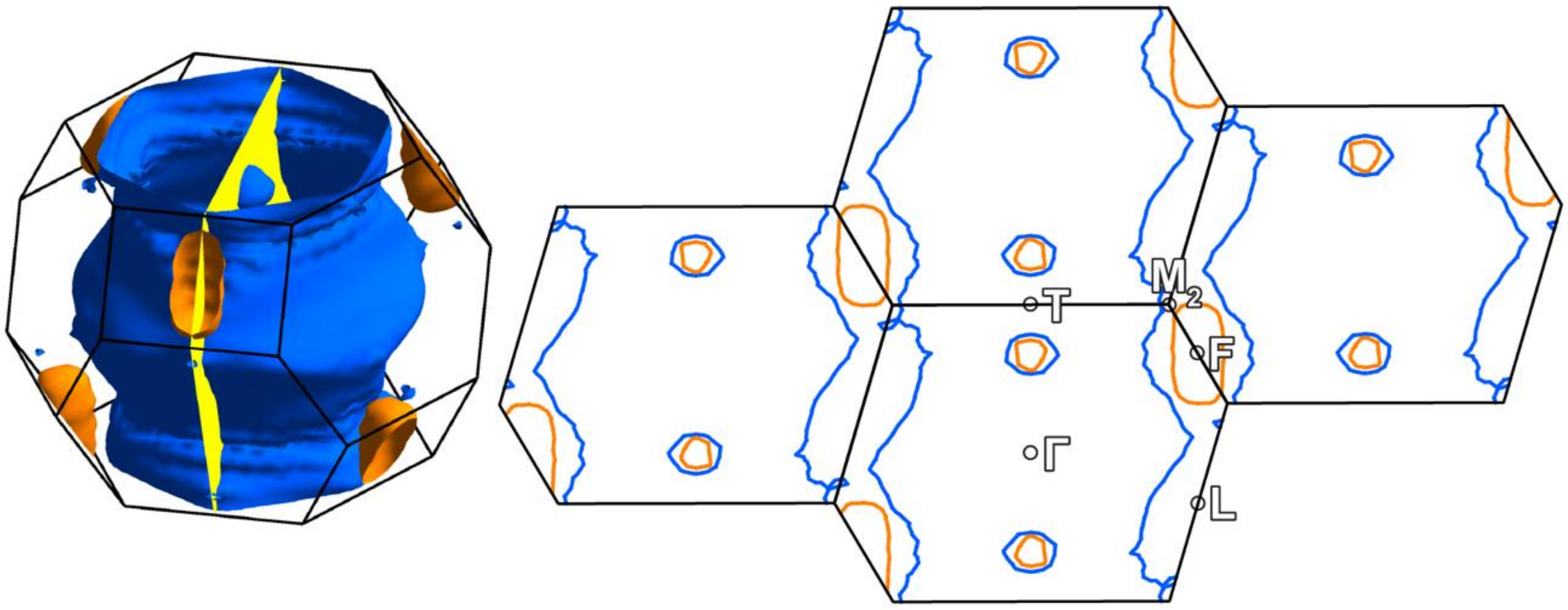

FIG. S3. Cross-section of the repeated BZ scheme of rhombohedral SVS in a plane passing through the Γ-T-F-L points as highlighted in yellow in the left panel. The jaggedness of the Fermi contour is an artifact of the k-mesh resolution.

## Possible Magnetic breakdown junctions in YVS

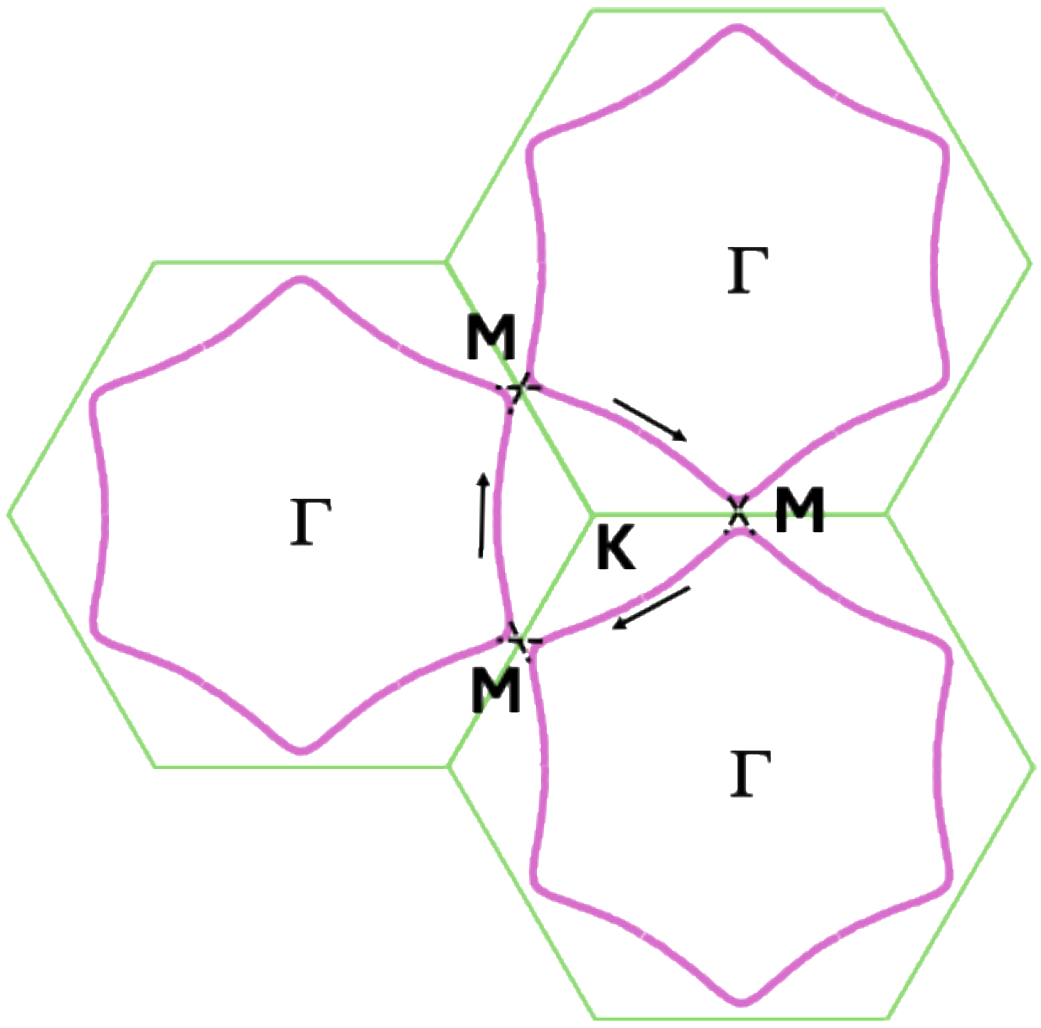

FIG. S4. Repeated Brillouin zone scheme of YVS in the $k_z = 0$ plane showing possible magnetic breakdown junctions near the M-points (black dotted lines). The arrows mark the sense of electron motion.

## DFT calculations of Quantum oscillations in YVS for an unshifted Fermi energy:

$F_\alpha$ = 39 T, $F_\beta$ = 113 T, $F_\gamma$ = 9746 T, neck-orbit: 5712 T

$m^*_\alpha = 0.21$, $m^*_\beta = 0.41$, $m^*_\gamma = 3.47$, neck-orbit: $m^*=1.23$

A down-shift by 10 meV in the Fermi energy corresponds to a reduction in electron count by 0.02 electrons per formula unit.

## Landau level fan diagrams for high-frequency bands

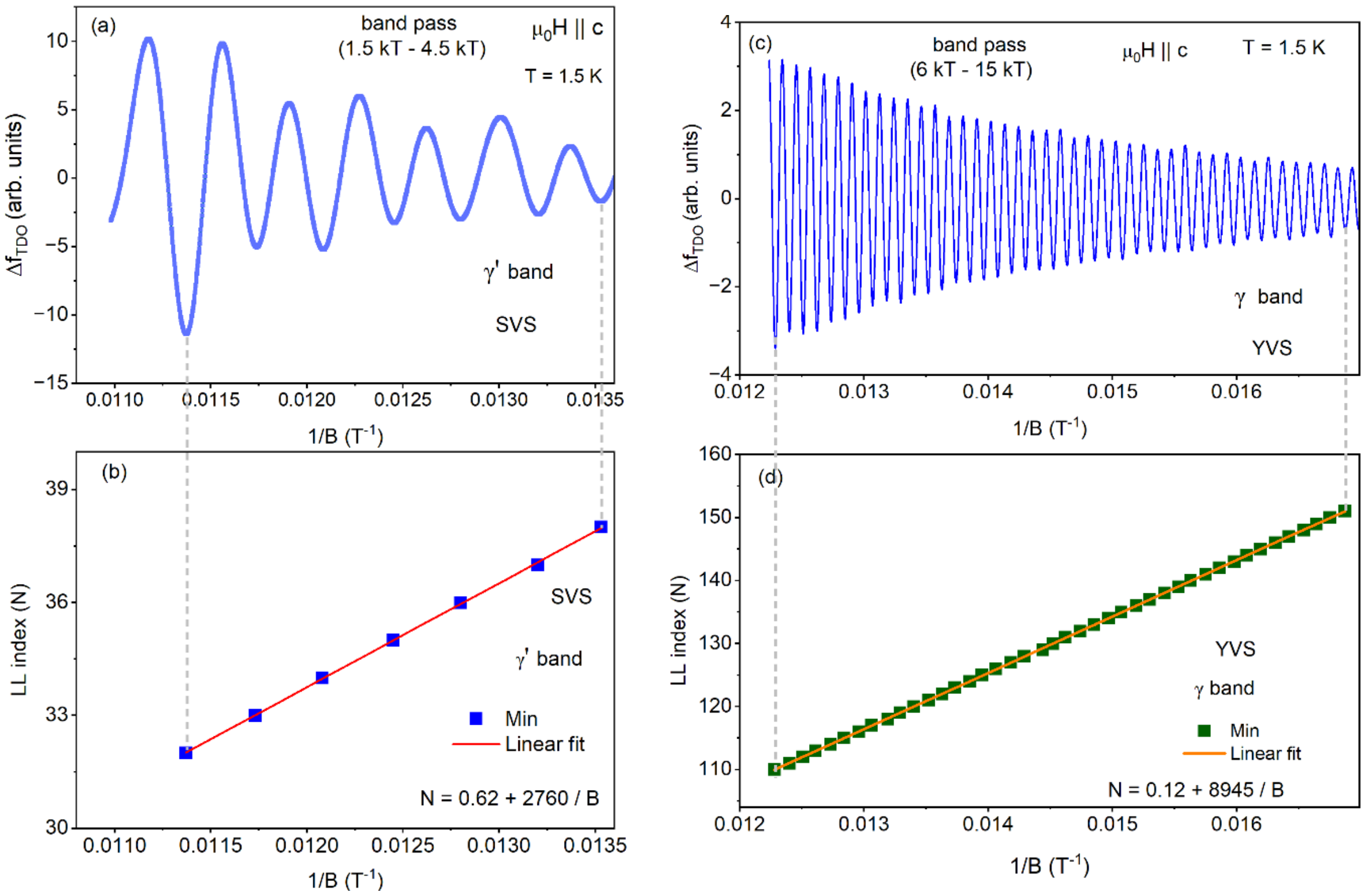

FIG. S5. (a) Oscillatory component of the TDO frequency shift,) $\Delta f_{TDO}$ of the $\gamma'$-band of $ScV_6Sn_6$ plotted as a function of inverse magnetic field ($B^{-1}$). (b) Landau fan diagram constructed from the SdH oscillations shown in frame (a). (c, d) Corresponding data for the $\gamma$-band of $YV_6Sn_6$. The solid lines in (b) and (d) represent linear fits of the data.

# Band structure and Fermi surface of $LuV_6Sn_6$

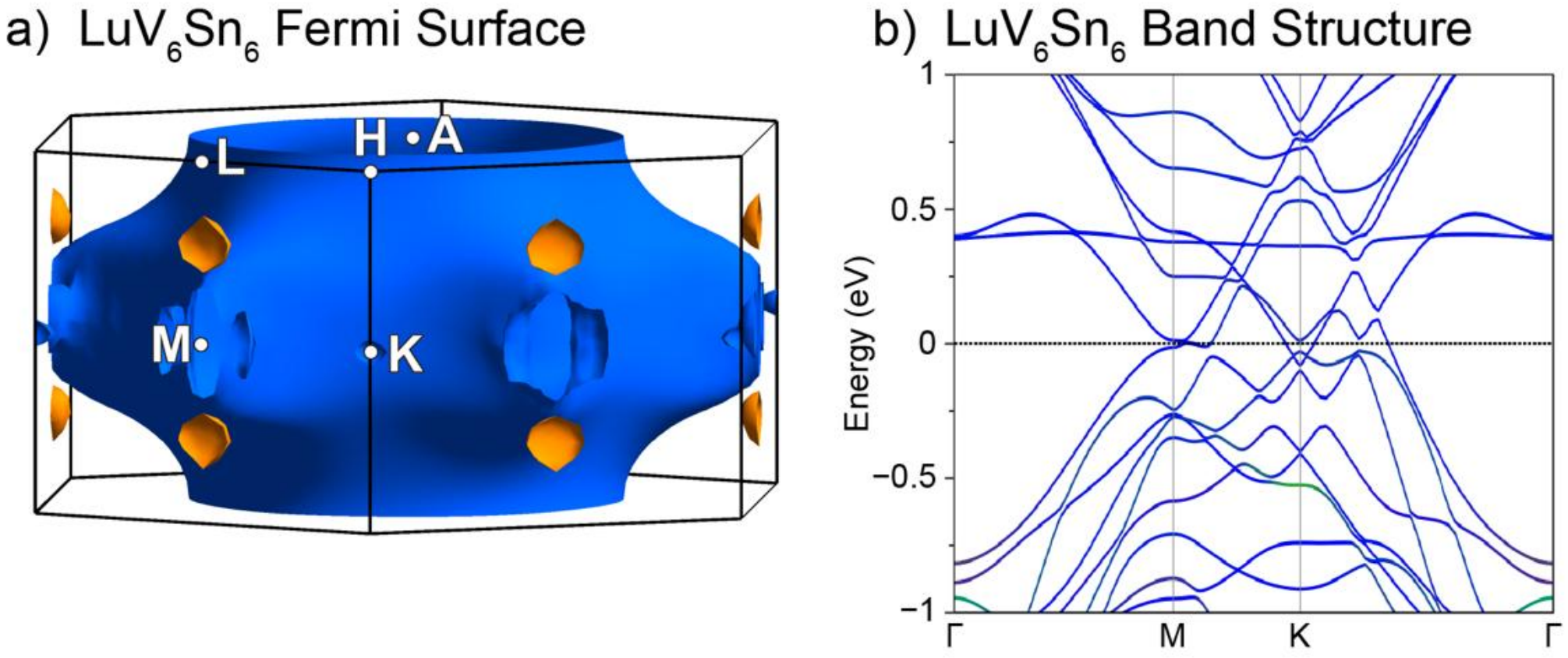

FIG. S6 (a) Fermi surface of $LuV_6Sn_6$ (LVS). Blue and orange represent Fermi surface sheets derived from different bands. (b) Band structure of LVS along selected high-symmetry *k*-paths.